\documentclass[final,3p,11pt]{elsarticle}
\usepackage{geometry}
\usepackage{graphicx}
\usepackage{amsmath}
\usepackage{xcolor}
\usepackage{amsthm}
\usepackage{amssymb}
\usepackage{lineno}
\usepackage{bm}
\usepackage{multirow}
\usepackage{subcaption}
\usepackage{threeparttable}
\usepackage{tabularx}
\usepackage{array}
\usepackage{booktabs}
\usepackage{hyperref}
\usepackage[linesnumbered,ruled,vlined,longend]{algorithm2e}
\makeatletter
\def\ps@pprintTitle{%
  \let\@oddhead\@empty
  \let\@evenhead\@empty
  \let\@oddfoot\@empty
  \let\@evenfoot\@oddfoot
}
\makeatother
\begin{document}

\begin{frontmatter}

\title{\textbf{Traffic consequences of human-referenced lane-changing\\by automated vehicles}}
\author[add1]{Yongju Kim}
\author[add2]{Wissam Kontar}
\author[add1]{Xinzhi Zhong}
\author[add1]{Sikai Chen}
\author[add1]{Soyoung Ahn\corref{cor1}}
\address[add1]{Department of Civil and Environmental Engineering, University of Wisconsin-Madison, USA}
\address[add2]{Department of Civil and Environmental Engineering, University of Nebraska-Lincoln, USA}
\cortext[cor1]{Corresponding author: sue.ahn@wisc.edu}

\begin{abstract}
This study investigates how two distinct dimensions of human-referenced discretionary lane-changing (LC) behavior, gain sensitivity to potential driving benefits and risk tolerance for reduced safety margins, affect traffic performance. We develop a factorized mixture-of-experts framework to learn these dimensions separately and construct four gain--risk-conditioned LC policies, which are compared with a pooled model trained on aggregated behavior and a rule-based policy. Using real-world trajectory data and mixed-traffic simulation, we evaluate their individual and joint effects on traffic stability, safety, and efficiency. Results show that risk conditioning has a more pronounced impact on stability, safety, and efficiency under congestion, whereas gain conditioning acts mainly through its interaction with risk conditioning. Rather than yielding intermediate outcomes, the pooled model performs comparably to the least favorable conditioned policies in most measures under congestion. Further, traffic-level outcomes are not determined by LC frequency or the immediate disturbance of individual LCs alone. These findings underscore the importance of selectively incorporating human driving tendencies into automated vehicle LC policies, not indiscriminately imitating human behavior.

\end{abstract}

\end{frontmatter}


\section{Introduction} \label{sec:intro}
As automated driving technology advances, the focus is shifting from whether automated vehicles (AVs) can execute driving tasks safely and reliably to how they should behave when interacting with surrounding road users. This shift is reflected in the concept of ``Drivership,'' which frames good driving as the alignment between driving behavior and societal expectations, beyond safety~\citep{fraade2024being}. Extending this perspective, responsible deployment of AV technology should consider how AV decisions affect surrounding vehicles and the broader traffic system, beyond the benefits and safety of the AV itself. A locally reasonable maneuver may impose additional braking, disturbances, or efficiency losses on neighboring vehicles, and repeated local decisions can accumulate into broader traffic consequences. Understanding these interactions is therefore important for designing AV behavior that can be responsibly integrated into mixed traffic.

One approach to this challenge is to learn from human driving behavior. Human drivers have accumulated experience interacting with other road users, and data-driven models can use observed trajectories to capture these interaction patterns. However, human driving is notoriously heterogeneous. Decisions are shaped by personal judgment, experience, and situational factors, and drivers may respond differently to similar traffic conditions~\citep{hidas2002modelling, zhang2022learning}. Such heterogeneity is difficult to represent through a single homogeneous decision pattern, and behavioral mixture can substantially affect traffic-level outcomes~\citep{zhong2024understanding, kontar2026capturing}. Data-driven models trained on pooled observations can capture aggregate human-referenced behavior but may be blind to differences among underlying decision tendencies. Likewise, driving-style classifications can capture behavioral variability but, when defined broadly, may conflate multiple tendencies within the same style. This distinction matters because different components of human-referenced behavior may have different consequences for neighboring vehicles and traffic performance.

Lane-changing (LC) is particularly relevant in this context. Although LC is a fundamental driving task, it can also be a culprit behind undesirable traffic phenomena. While well-timed and efficient LC can improve driving conditions and help harmonize flow and speed across lanes, poorly executed LC maneuvers can reduce bottleneck discharge rates at the onset of congestion~\citep{cassidy2005increasing, laval2006lane, laval2008microscopic} and trigger stop-and-go oscillations~\citep{mauch2002freeway, ahn2007freeway}. LC is typically categorized into mandatory and discretionary types. Mandatory LC occurs due to geometric or route constraints such as lane merging and lane drops, whereas discretionary LC is voluntarily performed to improve one's driving conditions based on driver preferences. The latter involves greater flexibility in whether and when to change lanes~\citep{zheng2014recent}, potentially leading to greater behavioral variability.

For discretionary LC, existing LC models interpret the behavioral tendencies through two distinct components of the decision process: the incentive for changing lanes (e.g., speed gain) and the safe gap-acceptance conditions required to execute the maneuver~\citep{kesting2007general, toledo2005lane}. Empirical evidence further suggests a tradeoff between these two components~\citep{li2021dynamic}. Building on this distinction, we focus on two behavioral dimensions: (1) \emph{gain sensitivity}, reflecting the tendency to pursue potential improvements in driving conditions, and (2) \emph{risk tolerance}, reflecting the tolerance for safety risk associated with target-lane gap acceptance. These dimensions provide the conceptual basis for representing human-referenced discretionary LC behavior in this study and examining its impacts on traffic. AV LC decision-making has evolved from hand-crafted rules toward learning-based and, more recently, end-to-end policies trained on large-scale driving data, which scale better to diverse traffic scenarios~\citep{chen2024end}. In such policies, the relative emphasis on gain and risk is learned implicitly from data, so the behavioral tendencies embedded in the training data may have systematic consequences for surrounding traffic.

Even so, AV LC behavior can differ from that observed among human drivers. A recent empirical study using the Waymo Open Dataset identified notable differences in discretionary LC behavior between AVs and human-driven vehicles (HDVs), including lead and lag gaps, LC duration, and acceleration variation~\citep{ali2024investigating}. In particular, AVs were found to accept larger gaps but take longer to complete LCs, which may prolong the period over which the maneuver affects both lanes and impose additional disturbances on the traffic stream. Thus, an LC decision that appears safe at the vehicle level may still have consequences for surrounding traffic. This motivates examining how the behavioral assumptions underlying LC decisions affect traffic beyond maneuver feasibility.

Building upon this perspective, this study examines how the behavioral assumptions embedded in AV LC policies shape traffic-level stability, safety, and efficiency. We focus on one specific question: \textit{how discretionary LC design choices translate into consequences for the surrounding vehicles and broader traffic.} To this end, we use a deterministic rule-based policy as a transparent, non-data-driven reference and develop two data-driven human-referenced formulations, a pooled model and a factorized mixture-of-experts (MoE) model, from observed trajectory data. The pooled model represents aggregate human-referenced behavior, whereas the MoE model separately learns gain- and risk-related decision tendencies and combines them to construct four gain--risk-conditioned policies. These policies are implemented in the Simulation of Urban MObility (SUMO) platform~\citep{lopez2018microscopic} and evaluated under varying traffic demands and AV penetration rates.

The primary contribution of this study is a behaviorally factorized framework to represent human-referenced discretionary lane-changing behavior. Rather than characterizing behavior through broad classifications of driving-style that may conflate multiple tendencies, the proposed framework represents gain sensitivity and risk tolerance as distinct dimensions, allowing their traffic consequences to be evaluated individually and jointly. The results show that risk conditioning has the most consistent relationship with traffic-level stability, safety, and efficiency under congestion, whereas gain conditioning affects traffic performance mainly through its interaction with risk conditioning. Moreover, the pooled model does not consistently yield intermediate outcomes among the conditioned policies, indicating that the traffic consequences of distinct decision tendencies cannot be inferred from a policy learned from aggregated LC behavior. Across all policies, traffic-level outcomes depend not only on LC frequency or the immediate disturbance of each LC but also on the conditions under which LCs are initiated. The rule-based reference further suggests that a simple rule with a clear speed-advantage requirement can benefit traffic, which informs which tendencies to incorporate. These findings shift the design question from whether AVs should broadly imitate human drivers to which human-referenced decision tendencies, if any, should be incorporated into AV LC policies and with what consequences for traffic.

The rest of the paper is organized as follows: Section~\ref{sec:literaturereview} reviews the related work on LC modeling. In Section~\ref{sec:modeldevelopment}, we introduce our modeling framework, detailing the key variables and methods used in the study. Section~\ref{sec:modeltraining} discusses the training process and evaluation results of our models. Section~\ref{sec:simulation_experiment} presents the simulation experiments, results, and discussion. Finally, Section~\ref{sec:conclusion} concludes the paper.

\section{Related work on lane-changing modeling} \label{sec:literaturereview}
Various approaches have been employed to study both mandatory and discretionary LC decision-making, including rule-based, probabilistic and behavioral, machine-learning, and other data-driven formulations~\citep{ma2023review}.

Microscopic traffic flow models analyze individual vehicle interactions using variables such as gap acceptance and headway. The Gipps model~\citep{gipps1986model}, a foundational rule-based model, structured the LC process into intention, condition, and execution phases. This model influenced subsequent developments such as the MITSIM model~\citep{yang1996microscopic}, which distinguished between mandatory and discretionary LC, and the CORSIM model~\citep{halati1997corsim}, which incorporated LC behavior into highway and urban traffic simulations. Such rule-based models offer transparent and consistent decision structures and are relatively straightforward to implement. However, their predefined rules and parameters provide limited flexibility for representing variability in human decision-making.

A core component of discretionary LC is the distinction between the incentive to change lanes and the conditions under which the maneuver can be safely executed. The MOBIL model~\citep{kesting2007general}, for example, explicitly separates an incentive criterion based on the anticipated acceleration advantage of a lane change from a safety criterion that constrains the resulting deceleration of the target-lane follower. Similarly, models with explicit target-lane choice distinguish the desirability of moving to an adjacent lane from the subsequent acceptance of an available target-lane gap~\citep{toledo2005lane}. Empirical studies further show that discretionary LC decisions reflect a tradeoff between efficiency-related benefits and safety considerations~\citep{li2021dynamic}. Together, these findings suggest that variation in discretionary LC decisions can arise from at least two conceptually separable considerations: the potential driving gain motivating the maneuver and the tolerance for safety risk associated with target-lane gap acceptance.

Probabilistic and behavioral models have introduced additional flexibility in representing these decisions. Gap-acceptance models, for example, account for stochastic responses to the available space between vehicles. \cite{yang2019examining} examined the relative distances required with respect to leading and following vehicles for LC execution, while \cite{weng2011modeling} developed a probabilistic gap-acceptance model using a binary logit formulation. \cite{chowdhury1997particle} extended existing LC rules to mixed fast- and slow-moving traffic, incorporating behaviors such as slower vehicles giving way and faster vehicles seeking advantageous lanes. Fuzzy-logic formulations have also been used to represent uncertainty and variability in LC decisions. \cite{das1999simulations} proposed a fuzzy LC model based on target-lane vehicle speed and vehicle headways, while \cite{moridpour2012lane} developed a fuzzy inference model tailored to heavy vehicles. \cite{balal2016binary} further modeled binary LC decisions using a fuzzy inference system validated with the NGSIM dataset. Game-theoretic approaches capture another aspect of LC behavior by explicitly representing interactions among vehicles~\citep{talebpour2015modeling}; for example, \cite{yu2018human} developed a model designed to learn and reproduce human LC behavior through strategic interactions with surrounding vehicles. More recently,~\cite{chung2026characterizing} characterized LC interactions as cooperative or defective behaviors, identifying systematic differences between AVs and HDVs.

Data-driven approaches provide another means of learning LC decisions directly from observed trajectories. \cite{liu2019novel} proposed a Bayesian optimization-based support vector machine (SVM) algorithm that outperformed conventional rule-based models in prediction accuracy, while \cite{kim2017prediction} combined neural networks and SVMs to improve driving-intention prediction. \cite{yoon2021interaction} used Gaussian process regression to estimate the distribution of LC behavioral parameters. More recently, deep-learning models have demonstrated strong capability in capturing nonlinear and temporal patterns in LC decision-making. For example, \cite{huang2018capturing} developed a deep-neural-network-based LC model that achieved improved predictive performance over traditional approaches. In a recent study, \cite{kim2027detecting} integrated a game-theoretic LC decision model with a long short-term memory (LSTM) network in a physics-guided neural framework to predict LC probability. Despite these advances, training on pooled trajectory observations without explicit behavioral conditioning tends to capture aggregate patterns across heterogeneous drivers. This can obscure differences in how individual drivers make LC decisions, which empirical studies have shown to exhibit substantial observed and unobserved heterogeneity~\citep{li2021assessment}.

Accordingly, increasing attention has been directed toward representing heterogeneity in LC behavior. Some studies incorporate random parameters to capture variation in driver responses~\citep{li2021assessment}, whereas others introduce driving-style information into data-driven LC models. For example,~\cite{zhang2022learning} incorporated the driving styles of both ego and surrounding vehicles into a learning-based discretionary LC model.~\cite{liu2025human} developed a human-like LC control strategy that combines human driving patterns with connected automated vehicle (CAV) control objectives at the trajectory level. These approaches demonstrate the importance of moving beyond homogeneous representations of human driving. However, broad driving-style categories may conflate multiple behavioral tendencies within a single style, making it difficult to isolate how specific components of the decision process influence LC behavior and its downstream traffic effects.

Taken together, prior studies demonstrate the importance of incorporating human-referenced behavior and behavioral heterogeneity into LC decision-making. However, two important gaps remain. Broad driving-style classifications may obscure distinct behavioral tendencies, particularly gain sensitivity and risk tolerance. Further, how distinct dimensions of LC behavioral heterogeneity individually and jointly influence traffic performance remains poorly understood, limiting our ability to identify which human-referenced behaviors are desirable for AV LC design. To address these gaps, this study decomposes gain sensitivity and risk tolerance as two fundamental dimensions of discretionary LC behavior and systematically examines their individual and joint impacts on traffic performance.

\section{Model development} \label{sec:modeldevelopment}
\begin{figure}[!htbp]
    \centering
    \includegraphics[width=0.9\textwidth]{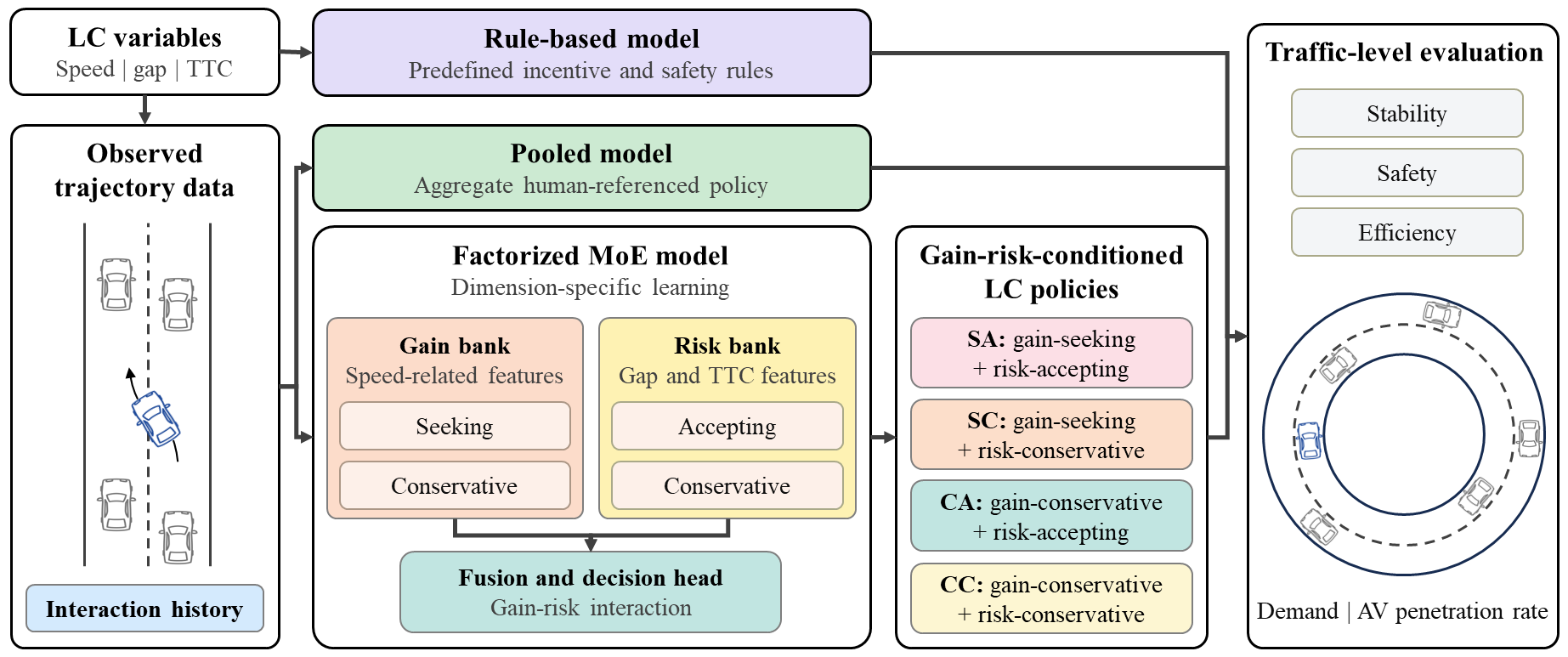}
    \caption{Framework for developing and evaluating rule-based and human-referenced lane-changing policies.}
    \label{fig:framework}
\end{figure}

This section develops the LC policies used in this study. Fig.~\ref{fig:framework} summarizes the modeling and evaluation process. Vehicle-interaction variables describing speed, gap, and time-to-collision (TTC) are used to construct the deterministic rule-based policy and trajectory histories for the data-driven models. The trajectory data are used to train a pooled model representing aggregate human-referenced behavior and a factorized mixture-of-experts (MoE) model that separates gain- and risk-related decision tendencies. The resulting rule-based, pooled, and four gain--risk-conditioned policies are evaluated in simulation in terms of traffic stability, safety, and efficiency.

\subsection{Preliminaries} \label{preliminaries}
\begin{figure}[!htbp]
    \centering
    \includegraphics[width=0.6\textwidth]{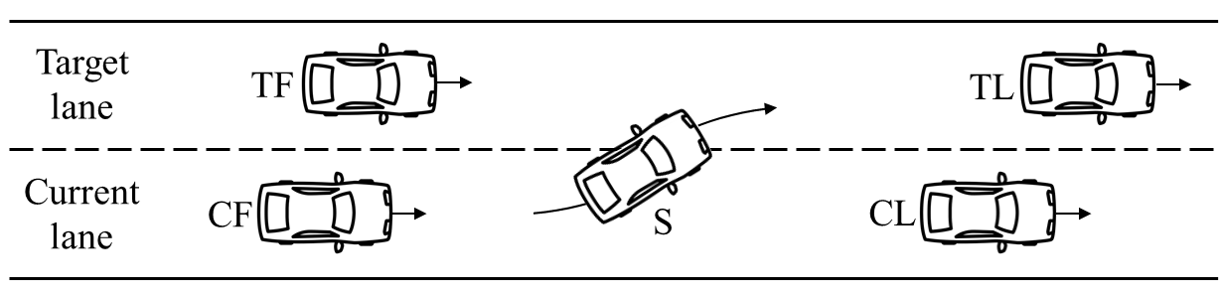}
    \caption{Vehicles involved in a lane-changing maneuver.}
    \label{fig:notation}
\end{figure}

A typical LC scenario is illustrated in Fig.~\ref{fig:notation}. The subject vehicle, denoted as $S$, attempts to move from its current lane to the target lane. The target-lane leader (TL), target-lane follower (TF), current-lane leader (CL), and current-lane follower (CF) define the surrounding vehicles considered in the interaction. The current-lane follower is shown for completeness but is not directly included in the LC decision formulation.

Table~\ref{tab:notation} summarizes the (1) speed, (2) gap, and (3) TTC variables used in the LC decision models. Gaps are measured from the rear bumper of the leading vehicle to the front bumper of the following vehicle. These quantities can be estimated using onboard sensing. The TTC measures are defined as

\begin{linenomath} \label{eq:ttc}
    \begin{gather}
TTC_{S}(t) =
\begin{cases}
\min \left( \frac{g_S(t)}{v_S(t)-v_{TL}(t)}, TTC_{\mathrm{max}} \right), & v_S(t) > v_{TL}(t), \\
TTC_{\mathrm{max}}, & \text{otherwise},
\end{cases}\\
TTC_{TF}(t) =
\begin{cases}
\min \left( \frac{g_{TF}(t)}{v_{TF}(t)-v_{S}(t)}, TTC_{\mathrm{max}} \right), & v_{TF}(t) > v_{S}(t), \\
TTC_{\mathrm{max}}, & \text{otherwise}.
\end{cases}
\end{gather}
\end{linenomath}

\noindent where $TTC_{\max}$ denotes an upper bound used for non-closing conditions and to limit excessively large TTC values. In this study, $TTC_{\max}$ is set to $30$~s~\citep{gautam2024latency}.

\begin{table}[!htbp]
    \caption{Variables describing vehicle interactions during LC decision-making.}\label{tab:notation}
    \resizebox{\textwidth}{!}{%
    \centering
    \begin{tabular}{l l l l}\hline
        Notation & Definition & Unit & Range\\\hline
        $v_{S}$ & Subject-vehicle speed & m/s & $\geq0$\\
        $v_{CL}$ & Current-lane leader speed & m/s & $\geq0$\\
        $v_{TL}$ & Target-lane leader speed & m/s & $\geq0$\\
        $v_{TF}$ & Target-lane follower speed & m/s & $\geq0$\\
        $v_{limit}$ & Speed limit & m/s & $\geq0$\\
        $g_{S}$ & Lead gap with target leader & m & $\geq0$\\
        $g_{TF}$ & Lag gap with target follower & m & $\geq0$\\
        $g_{S, \min}$ & Minimum lead gap & m & $\geq0$\\
        $g_{TF, \min}$ & Minimum lag gap & m & $\geq0$\\
        $TTC_{S}$ & Time-to-collision between subject and target leader & s & $0 \leq TTC_S \leq TTC_{\max}$\\
        $TTC_{TF}$ & Time-to-collision between target follower and subject & s & $0 \leq TTC_{TF} \leq TTC_{\max}$\\\hline
    \end{tabular}%
    }
\end{table}

\subsection{Deterministic rule-based model} \label{sec:rule-based}
A deterministic rule-based model is used as a transparent, non-data-driven baseline for AV LC decision-making. Although commercial AV systems increasingly rely on learned policies, an explicit rule remains a useful reference: its decision criteria can be inspected and verified directly, whereas learned and end-to-end policies are harder to interpret~\citep{chen2024end}. Because detailed commercial AV LC algorithms are generally confidential and may incorporate both rule-based and learning-based components \citep{abrams2022real}, we construct the deterministic baseline based on established models in the academic literature. In this study, we draw on an LC collision prevention system~\citep{mar2005car} to provide a structured benchmark rather than reproduce the proprietary LC logic of a particular commercial AV. As summarized in Algorithm \ref{algo:algorithm1}, the AV initiates a lane change when predefined incentive and safety conditions are satisfied. These conditions determine whether the subject vehicle is constrained by its current leader, whether the target lane offers a favorable speed condition, and whether sufficient lead and lag gaps are available.

\begin{algorithm}[!htbp]
\SetAlgoLined
\caption{Rule-based AV lane-changing pseudocode}
\label{algo:algorithm1}

\textbf{Input}: $v_{S}$, $v_{CL}$, $v_{limit}$, $v_{TL}$, $g_{S}$, $g_{TF}$, $g_{S, \min}$, $g_{TF, \min}$ \;

\eIf{$\left(v_{CL} \leq v_{S} \leq v_{limit}\right)$ and $\left(v_{TL} \geq v_{S}\right)$ and $\left(g_{S} \geq g_{S, \min}\right)$ and $\left(g_{TF} \geq g_{TF, \min}\right)$}
{
{Yes, Initiate an LC}
}
{No, Stay in the Current Lane}

\end{algorithm}

To define the minimum acceptable gap, we use the constant time headway formulation~\citep{ioannou1993autonomous}:

\begin{equation}
g_{S, \min}(t)=h_{S}v_{S}(t)+g_{0},
\qquad
g_{TF, \min}(t)=h_{TF}v_{TF}(t)+g_{0},
\end{equation}

\noindent where $h_S$ and $h_{TF}$ denote the minimum time headways to the target-lane leader and follower, respectively, and $g_0$ is the minimum standstill gap. In this study, we set $h_S=h_{TF}=0.1$~s and $g_0=1.0$~m to avoid trivially low LC frequency in the ring-road simulations. Sensitivity to these parameters is examined in~\ref{sec:appendix_rule}.

\subsection{Human-referenced lane-changing models}
We refer to LC models learned from observed human trajectories as \textit{human-referenced}, with human decisions serving as an empirical reference for AV policy design rather than as a prescriptive behavioral target. Two data-driven formulations are considered, differing in how they treat heterogeneity in the observed decisions. The pooled model learns a single LC policy from all observations without explicit behavioral conditioning and therefore captures aggregate human-referenced behavior. The factorized MoE model instead separates gain sensitivity and risk tolerance into different expert modules and combines them to construct four gain--risk-conditioned policies. Unlike the aggregate representation, the proposed formulation treats gain and risk as separate behavioral dimensions, allowing their traffic consequences to be examined independently and jointly. The resulting conditioned policies are controlled AV design alternatives rather than distinct human driver types. Note that we select these two dimensions because they are theoretically grounded in classic LC models, operationally measurable, and directly actionable for AV policy design.

Here, a behavioral tendency refers to a maneuver-level regularity in the conditions under which a discretionary LC decision is made, operationalized by the gain and risk indices computed over the one-second interval preceding the decision time $t_{decision}$ (Eqs.~\ref{eq:gain},~\ref{eq:risk}). Tendencies are relative to the sample distribution and reflect both driver choice and the opportunities offered by traffic; they should not be interpreted as latent driver traits.

\subsubsection{Decision formulation}
Both the pooled and gain--risk-conditioned models formulate LC initiation as a probabilistic decision based on the recent interaction history. Let $\mathbf{x}(t)$ denote the interaction feature vector used by a given model component at time $t$. To account for the temporal evolution preceding an LC decision, the model uses a sequence of $H$ consecutive observations,

\begin{equation}
\mathbf{X}(t)=[ \mathbf{x}(t-H+1), \ldots, \mathbf{x}(t)],
\end{equation}

\noindent where $H$ denotes the length of the observation window. Given the observation sequence, the model estimates the probability of initiating an LC as 

\begin{equation}
p(t) = P\left( y(t)=1 \mid \mathbf{X}(t) \right),
\end{equation}

\noindent where

\begin{equation}
y(t) =
\begin{cases}
1, & \text{initiate an LC,} \\
0, & \text{stay in the current lane}.
\end{cases}
\end{equation}

The resulting LC probability is converted into a binary LC decision using a validation-selected threshold, as described in Section~\ref{sec:modeltraining}.

\subsubsection{Pooled lane-changing model}
The pooled model provides an aggregate human-referenced LC policy without explicit behavioral conditioning. It learns a single nonlinear decision function from the mixture of behavioral tendencies observed in the trajectory data. The pooled model estimates the marginal LC probability over the mixture of tendencies in the data, weighted by their empirical frequencies. It represents the average of observed behavior, not the behavior of an average driver. We thus treat it as an aggregate policy and compare it with the conditioned policies empirically.

The pooled model uses the complete set of interaction features provided to the gain and risk branches of the MoE model. Its instantaneous feature vector is defined as

\begin{equation} \label{eq:input}
\mathbf{x}^P(t) = \left[ v_S, v_{CL}-v_S, v_{TL}-v_S, v_{TF}-v_S, g_S, g_{TF}, TTC_{S}, TTC_{TF} \right],
\end{equation}

\noindent with the corresponding observation history $\mathbf{X}^P(t)= \left[ \mathbf{x}^P(t-H+1), \ldots, \mathbf{x}^P(t) \right]$.

The pooled model processes the observation history using a gated recurrent unit (GRU) encoder, whose gated memory mechanism is well suited to capturing temporal dependencies in sequential vehicle interactions~\citep{cho2014learning}. The resulting latent representation is mapped through a common decision head and sigmoid activation to the probability of initiating an LC.

\begin{linenomath}
    \begin{gather}
    \mathbf{h}^P(t)=f^P_{\mathrm{enc}}(\mathbf{X}^P(t)),\\
    p^P(t)=\sigma(f^P_{\mathrm{out}}(\mathbf{h}^P(t))),
    \end{gather}
\end{linenomath}

\noindent where $f^P_{\mathrm{enc}}(\cdot)$ denotes the GRU encoder of the pooled model, $\mathbf{h}^P(t)$ is the resulting latent representation of the interaction history, and $f^P_{\mathrm{out}}(\cdot)$ denotes the decision head. The sigmoid function $\sigma(\cdot)$ maps the model output to an LC probability between 0 and 1.

\subsubsection{Factorized mixture-of-experts model} \label{sec:factorized}
The proposed MoE model factorizes behavioral heterogeneity along two dimensions: gain sensitivity and risk tolerance. These dimensions are motivated by the common distinction in discretionary LC modeling between the incentive to change lanes and the safety conditions under which a target-lane gap is accepted~\citep{kesting2007general, toledo2005lane, li2021dynamic}. They are not intended to exhaust all sources of human behavioral heterogeneity, but to isolate two components that are directly relevant to discretionary LC decisions.

Gain sensitivity represents the tendency to initiate an LC in pursuit of improved driving conditions. It is characterized using speed-related interactions in the current and target lanes, including the relative speeds between the subject vehicle and the corresponding leading vehicles. A gain-seeking policy is more inclined to initiate an LC even when the expected gain is modest, while a gain-conservative policy is associated with larger potential driving benefits. Risk tolerance describes the willingness to initiate an LC under limited target-lane safety margins. It is characterized using the available lead and lag gaps in the target lane and their associated relative-speed conditions. A risk-accepting policy is associated with LCs under smaller safety margins, while a risk-conservative policy requires larger margins. These labels are based on observed conditions under which LCs occur, rather than fixed behavioral constraints or directly measured driver preferences.

The factorized MoE formulation is adopted to preserve the distinction between gain- and risk-related tendencies rather than learning both through a single pooled mapping. Specialized gain and risk experts allow each dimension to be learned separately and subsequently recombined, supporting evaluation of their individual and joint traffic consequences. This factorization also reduces dependence on the empirical frequency of specific joint combinations. 
Because gain and risk may be associated in observed human behavior, the four joint combinations can have unequal sample sizes. Training a separate expert for each group could therefore leave the less frequent groups poorly estimated. Instead, the gain- and risk-related tendencies are learned from their respective marginal observations and combined at the decision stage.

Unlike conventional MoE formulations, where a gating function learns expert assignment from the input~\citep{jacobs1991adaptive}, the proposed model uses externally specified one-hot routing based on the gain and risk labels. Expert selection is therefore fixed by the assigned behavioral labels, not inferred by the model. The gain expert bank $\mathcal{E}^G = \{ E^G_{S}, E^G_{C}\}$ contains a gain-seeking expert $E^G_{S}$ and a gain-conservative expert $E^G_{C}$, whereas the risk expert bank $\mathcal{E}^R = \{ E^R_{A}, E^R_{C}\}$ contains a risk-accepting expert $E^R_{A}$ and a risk-conservative expert $E^R_{C}$. Each expert learns a latent representation for its behavioral tendency rather than a complete LC policy.

To preserve this factorization, the gain and risk branches primarily use features associated with their corresponding behavioral dimensions, while the target-lane relative speed enters both branches. At each time step, the gain-related feature vector is defined as

\begin{equation}
\mathbf{x}^G(t) = \left[ v_S, v_{CL}-v_S, v_{TL}-v_S \right],
\end{equation}

\noindent where the relative-speed terms characterize the potential improvement in driving conditions between the current and target lanes. Similarly, the risk-related feature vector is defined as

\begin{equation}
\mathbf{x}^R(t) = \left[ v_S-v_{TL}, v_{TF}-v_S, g_S, g_{TF}, TTC_{S}, TTC_{TF} \right],
\end{equation}

\noindent where the relative-speed, gap, and TTC measures characterize the available safety margins with respect to the leading and following vehicles in the target lane. The corresponding observation histories are

\begin{equation}
\mathbf{X}^d(t)=[\mathbf{x}^d(t-H+1),\ldots,\mathbf{x}^d(t)],
\qquad d\in\{G,R\}.
\end{equation}

Each sequence is processed by a separate GRU encoder to obtain a gain- or risk-specific temporal representation,

\begin{equation}
\mathbf{h}^G(t)=f^G_{\mathrm{enc}}(\mathbf{X}^G(t)), \qquad \mathbf{h}^R(t)=f^R_{\mathrm{enc}}(\mathbf{X}^R(t)),
\end{equation}

\noindent where $f^G_{\mathrm{enc}}(\cdot)$ and $f^R_{\mathrm{enc}}(\cdot)$ denote the gain and risk encoders, respectively.

One-hot routing vectors select one expert from each behavioral dimension. The gain- and risk-specific routing vectors are defined as

\begin{equation}
\alpha^G = [ \alpha^G_{S}, \alpha^G_{C}],
\qquad
\alpha^R = [ \alpha^R_{A}, \alpha^R_{C}].
\end{equation}

The selected gain- and risk-specific representations are

\begin{equation}
    \mathbf{z}^G(t) = \sum_{g \in \{S, C\}} \alpha^G_g E^G_g (\mathbf{h}^G(t)),
    \qquad
    \mathbf{z}^R(t) = \sum_{r \in \{A, C\}} \alpha^R_r E^R_r (\mathbf{h}^R(t)).
\end{equation}

\noindent For example, the gain-seeking and risk-conservative policy activates the gain-seeking expert through $\alpha^G=[1, 0]$ and the risk-conservative expert through $\alpha^R=[0, 1]$. The two gain-routing options and two risk-routing options define four possible gain--risk combinations, summarized in Table~\ref{tab:policy}. Less frequently observed combinations can also be constructed as controlled AV design alternatives.

\begin{table}[!htbp]
    \caption{Gain--risk-conditioned AV LC policies constructed by combining gain- and risk-specific expert routing.}\label{tab:policy}
    \centering
    \begin{tabular}{llll}\hline
        Policy & Gain routing & Risk routing & Interpretation \\\hline
        SA & $[1, 0]$ & $[1, 0]$ & Gain-seeking and risk-accepting \\
        SC & $[1, 0]$ & $[0, 1]$ & Gain-seeking and risk-conservative \\
        CA & $[0, 1]$ & $[1, 0]$ & Gain-conservative and risk-accepting \\
        CC & $[0, 1]$ & $[0, 1]$ & Gain-conservative and risk-conservative \\\hline
    \end{tabular}
\end{table}

For each policy, the selected gain and risk representations are combined to produce a gain--risk-conditioned LC probability.

\begin{equation}
p^{(g, r)}(t) = \sigma \left[ f_{\mathrm{fusion}} \left( \left[ \mathbf{z}^G(t); \mathbf{z}^R(t); \mathbf{z}^G(t) \odot \mathbf{z}^R(t) \right] \right) \right].
\end{equation}

\noindent Here, $g \in \{S, C\}$ and $r \in \{A, C\}$ indicate the selected gain and risk experts, respectively. The operator $\odot$ denotes element-wise multiplication, which represents interactions between the two behavioral dimensions. The gain and risk experts produce the same latent dimension, allowing their element-wise interaction to be included in the fusion layer. The fusion function maps the combined representations to a scalar logit, which is converted to an LC probability through the sigmoid function.

The interaction term allows the influence of a gain-related tendency to vary according to the selected risk tendency. For example, the combined model may assign a higher LC probability under favorable target-lane conditions while assigning a lower probability when the available safety margin is limited, depending on the selected gain and risk experts.

The pooled and gain--risk-conditioned models use the same underlying interaction information and LC decision output to support controlled comparisons in simulation. In each gain--risk-conditioned scenario, one gain expert and one risk expert remain fixed throughout each simulation; the routing mechanism does not adapt to traffic-system performance.

\section{Model training and evaluation} \label{sec:modeltraining}
This section describes the trajectory data, decision and behavioral labeling procedures, and the training and evaluation of the pooled and factorized MoE models.

\subsection{Lane-changing trajectory data}
The vehicle trajectories were derived from the I-24 MOTION dataset \citep{gloudemans202324}, a camera-based trajectory generation system deployed along Interstate 24 in Nashville, Tennessee. We use the publicly available ``INCEPTION'' dataset, which provides high-resolution vehicle trajectories sampled at 25 Hz over a multi-lane freeway environment.

The trajectory data were processed as follows.

\begin{itemize}
    \item Westbound trajectories from pole 20 to pole 32 were extracted to focus on a basic freeway segment away from major merge and diverge areas.
    \item Vehicles traveling in lanes 1 and 2 were considered to increase the likelihood of capturing discretionary LC maneuvers.
    \item Only passenger cars with complete surrounding-vehicle information were retained.
    \item LC maneuvers involving rapid successive lane changes within a three-second window or incomplete trajectories were excluded.
    \item The LC start time, $t_{start}$, was identified as the first instance at which the lateral speed of the subject vehicle exceeded 0.2 m/s~\citep{wang2014investigation}.
    \item The resulting trajectories were manually reviewed to address missing or mismatched surrounding-vehicle information.
\end{itemize}

Data from November 29 were used for training and validation with an 8:2 trajectory-level split stratified by the joint gain--risk label, while data from November 30 were reserved as a test set. The split was performed before sequence construction to prevent overlap across datasets. After preprocessing, 1,028 trajectories from November 29 were divided into 822 training and 206 validation trajectories, and 948 trajectories from November 30 were retained for testing.

\subsection{Decision and behavioral labeling} \label{sec:behavior_labeling}

The LC decision labels follow the procedure developed in our previous study~\citep{kim2027detecting}. Because the decision instant is not directly observable from trajectory data, three time points are considered: $t_{intent}$, $t_{decision}$, and $t_{start}$. The decision time $t_{decision}$ is estimated from a gradient-boosted LC probability curve calibrated to a population-average reaction time of $1$~s, while allowing trajectory-specific reaction times. The intent time is then defined as $t_{intent}=t_{decision}-2$~s. Observations in $[t_{intent},t_{decision})$ are labeled $y=0$ and those in $[t_{decision},t_{start}]$ are labeled $y=1$, representing the gap-seeking and post-decision reaction phases, respectively. Further details are provided in~\cite{kim2027detecting}.

Each trajectory is also assigned separate gain and risk labels for routing within the factorized MoE model. These maneuver-level labels are computed from traffic states during the one-second interval immediately preceding $t_{decision}$.

The gain index is defined as

\begin{equation} \label{eq:gain}
B_i^G = 
\frac{1}{|\mathcal{T}_i|}
\sum_{t\in\mathcal{T}_i}
\left[v_{TL}(t)-v_{CL}(t)\right],
\end{equation}

\noindent where $\mathcal{T}_i$ denotes the one-second observation interval immediately preceding $t_{decision}$ for trajectory $i$. A smaller $B_i^G$ indicates that the LC was initiated under a smaller target-lane speed advantage and is therefore associated with gain-seeking behavior, whereas a larger value represents gain-conservative behavior.

The corresponding risk index is defined using the more critical of the front and rear TTC measures,

\begin{equation} \label{eq:risk}
B_i^R = 
\frac{1}{|\mathcal{T}_i|}
\sum_{t\in\mathcal{T}_i}
\min
\left[
TTC_S(t),TTC_{TF}(t)
\right].
\end{equation}

\noindent A smaller $B_i^R$ represents an LC performed under a smaller safety (TTC) margin and is associated with risk-accepting behavior, whereas a larger value represents risk-conservative behavior. The gain and risk labels are determined independently using thresholds $c^G$ and $c^R$ estimated from the corresponding distributions in the training data:

\begin{equation} \label{eq:labeling}
z_i^G=
\begin{cases}
S, & B_i^G \leq c^G,\\
C, & B_i^G > c^G,
\end{cases}
\qquad
z_i^R=
\begin{cases}
A, & B_i^R \leq c^R,\\
C, & B_i^R > c^R.
\end{cases}
\end{equation}

The thresholds $c^G$ and $c^R$ are defined as the medians of the corresponding indices in the training and validation data, and are applied unchanged to validation and test trajectories. Because gain and risk are labeled independently, their joint combinations need not occur at equal frequencies. The indices are used only to determine routing labels; model inputs are the full dimension-specific feature sets defined in Section~\ref{sec:factorized}.

Because the gain index is based on the relative speed between the target- and current-lane leaders, it captures a speed-based component of LC incentive rather than the complete utility of a discretionary LC. A negative value indicates that the target-lane leader is traveling more slowly than the current-lane leader. This does not necessarily imply that the LC provides no benefit, as discretionary LC may also be motivated by other improvements in driving conditions, such as obtaining a larger gap. In addition, returning to the original lane after overtaking a slower vehicle may still motivate a discretionary LC~\citep{zhang2025investigation}.

\begin{figure}[!htbp]
    \centering
    \includegraphics[width=0.85\textwidth]{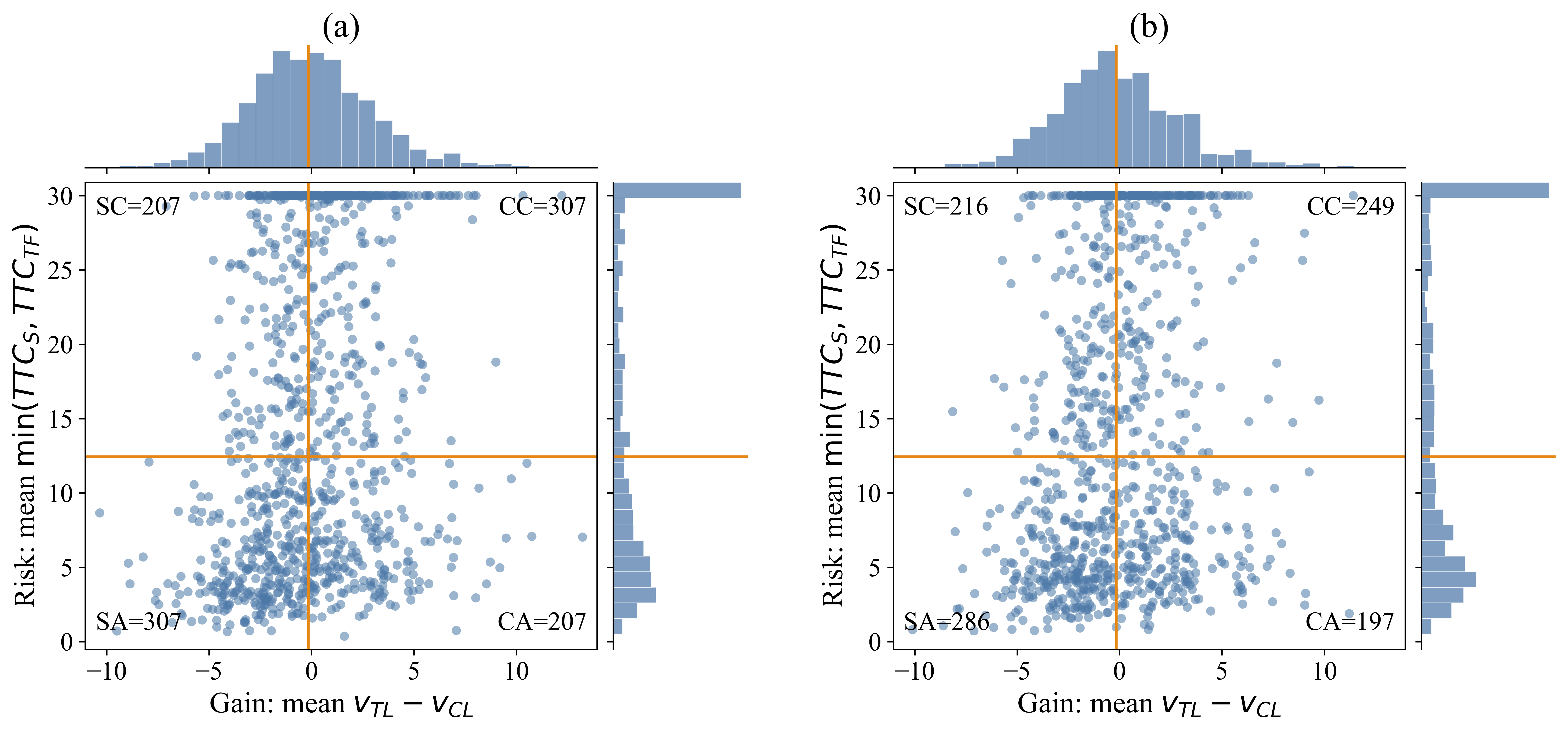}
    \caption{Gain- and risk-related behavioral distributions in the training and independent test datasets: (a) training and validation data and (b) test data. The gain and risk thresholds are determined from the training data and applied unchanged to the test data.}
    \label{fig:scatter}
\end{figure}

The resulting joint distributions are shown in Fig.~\ref{fig:scatter}. Applying independent median splits to the gain and risk indices produces approximately balanced marginal groups, while the four joint combinations remain unequal. In particular, SA and CC are more prevalent than SC and CA in the training data, and a similar pattern is observed in the independent test data. The unequal joint frequencies indicate that gain and risk are associated in the observed trajectories. The factorized model accommodates this association by learning the gain- and risk-related tendencies from their respective marginal observations and combining them at the decision stage, rather than fitting separate models to the smaller joint subsets.

\begin{figure}[!htbp]
    \centering
    \includegraphics[width=0.85\textwidth]{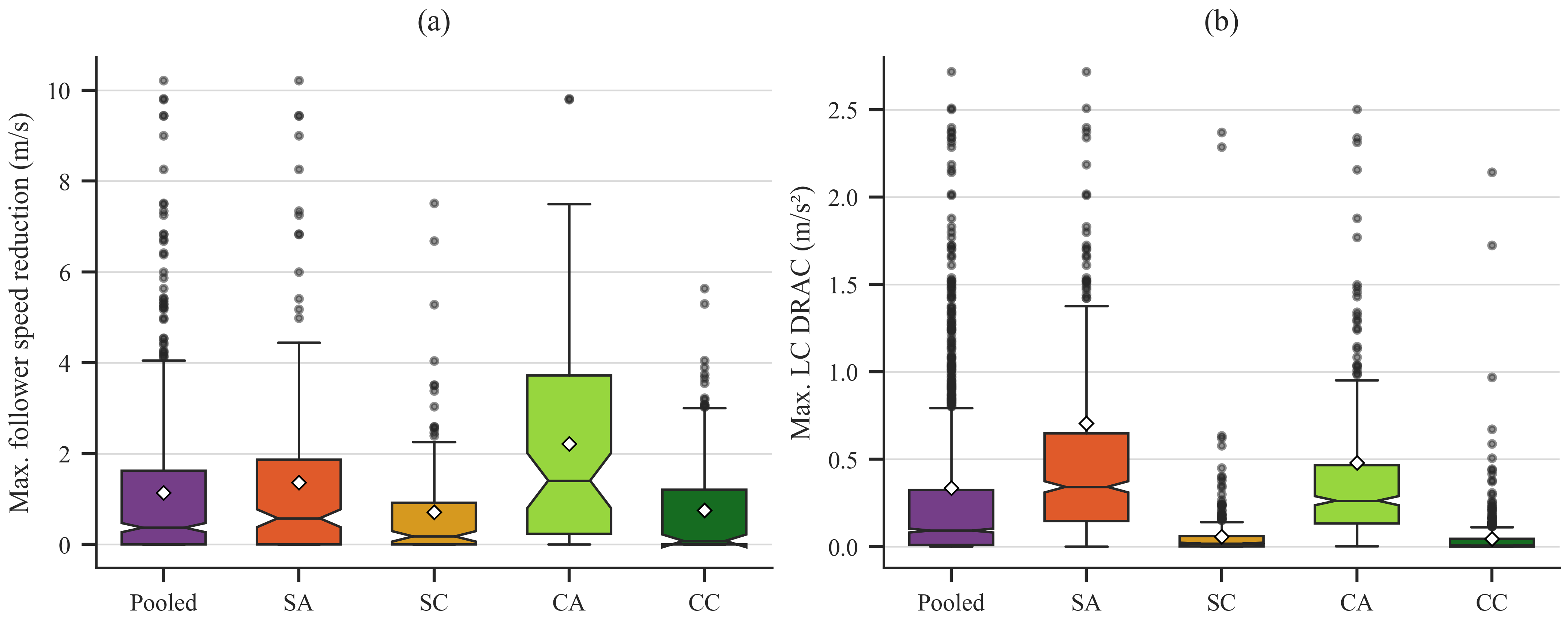}
    \caption{Stability- and safety-related characteristics of empirically observed LCs stratified by gain--risk labels: (a) maximum speed reduction of the immediate target-lane follower over the 5-s window following the LC and (b) maximum LC DRAC. Boxes indicate the interquartile range, center lines indicate the median, whiskers extend to 1.5 times the interquartile range, circles denote observations outside the whiskers, and white diamonds indicate the mean.}
    \label{fig:empirical}
\end{figure}

To examine whether the behavioral labels correspond to observable differences in LC interactions, Fig.~\ref{fig:empirical} compares two stability- and safety-related measures across the labeled trajectories. Maximum speed reduction of the immediate target-lane follower over the subsequent 5-s window captures the local disturbance following the LC, while the maximum LC deceleration rate to avoid collision (DRAC) characterizes the severity of the interaction at the maneuver. The risk dimension shows a clearer separation: risk-accepting groups (SA and CA) exhibit greater follower speed reductions and larger maximum DRAC than their risk-conservative counterparts (SC and CC). In contrast, differences associated with gain sensitivity are less consistent across the two measures. The pooled group aggregates all observed trajectories and therefore does not correspond to a specific gain--risk tendency. These results indicate that the risk-related labels are associated with differences not only in pre-LC TTC margins but also in the safety and stability characteristics of the resulting maneuvers.

\subsection{Model training}
The pooled and factorized MoE models are trained using the same trajectory sequences and LC decision labels. All continuous inputs are standardized using statistics computed from the training set and the same transformation is applied to the validation and test sets. The pooled model uses all observations without behavioral routing, whereas the MoE retains the maneuver-level gain and risk labels defined in Eq.~\ref{eq:labeling} throughout each observation sequence. During MoE training, the corresponding gain and risk experts and the shared fusion layer are optimized jointly, allowing each expert to learn from all trajectories associated with its behavioral dimension.

Both models are trained to minimize a binary cross-entropy loss,

\begin{equation}
\mathcal{L} =
-\frac{1}{N}
\sum_{n=1}^{N}
\left[
y_n \log(p_n)
+
(1-y_n)\log(1-p_n)
\right],
\end{equation}

\noindent where $p_n$ denotes the predicted LC probability for observation $n$ and $y_n$ is the corresponding decision label. For the pooled model, $p_n=p^P_n$, whereas for the MoE model, $p_n=p_n^{(g,r)}$ according to the assigned gain and risk routing labels. Model selection and early stopping are based on the area under the receiver operating characteristic curve (ROC-AUC) on the validation set, while the binary decision threshold is selected by maximizing balanced accuracy. The model architectures and training settings are summarized in~\ref{sec:appendix_model}.

\subsection{Model evaluation} \label{sec:model_eval}
The objective of the factorized MoE is to learn and distinguish human-referenced LC behaviors along the gain and risk dimensions, rather than to maximize the prediction accuracy of LC timing. Model evaluation therefore focuses on whether gain and risk conditioning produce distinct decision responses consistent with their intended behavioral interpretations. To this end, the four conditioned policies are applied to the same independent test trajectories. For each trajectory and policy, the LC decision is taken as the first time step at which the predicted LC probability reaches the decision threshold, and the gain and risk indices (Eqs.~\ref{eq:gain}, \ref{eq:risk}) are computed over the preceding 1~s. Because all policies are queried on identical interaction histories, differences in their decisions reflect the conditioning alone.

\begin{figure}[!htbp]
    \centering
    \includegraphics[width=0.85\textwidth]{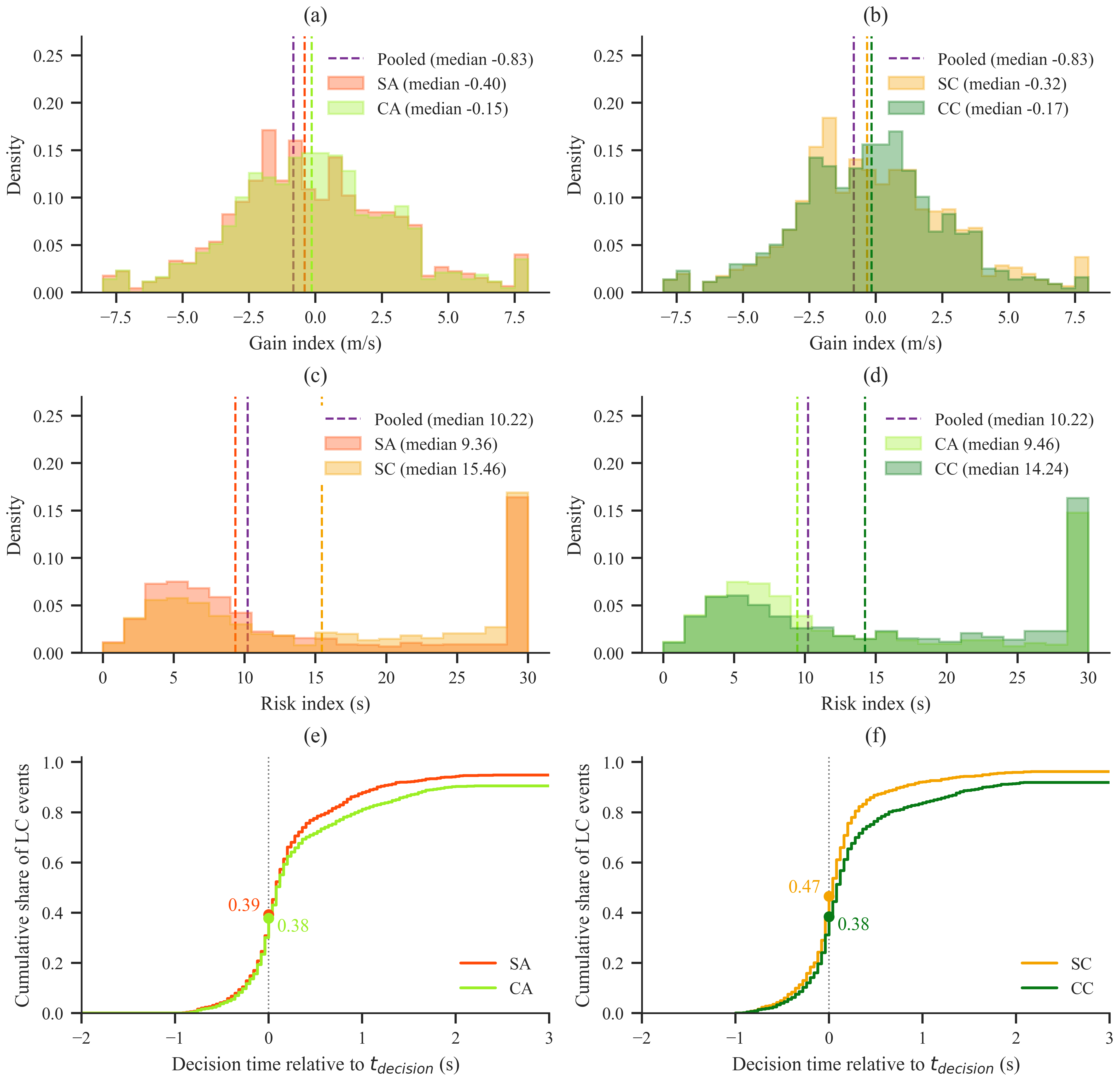}
    \caption{Gain and risk indices and decision timing of each conditioned policy, applied to the same test trajectories: (a, b) gain index of gain-seeking and gain-conservative policies at fixed risk conditioning, (c, d) risk index of risk-accepting and risk-conservative policies at fixed gain conditioning, and (e, f) cumulative share of LC events by the time of the predicted decision relative to $t_{decision}$. Dashed lines in (a--d) indicate medians, with the pooled policy shown for reference. Values beyond the axis range are placed in the end bins, and 30~s corresponds to the TTC cap.}
    \label{fig:test_policy}
\end{figure}

Fig.~\ref{fig:test_policy} shows the resulting distributions. Risk-conservative policies initiate LCs under substantially larger TTC margins than their risk-accepting counterparts at both levels of gain conditioning (Figs.~\ref{fig:test_policy}c, d). Gain-seeking policies initiate LCs under smaller speed advantages than gain-conservative policies (Figs.~\ref{fig:test_policy}a, b), although the separation is much smaller than that of risk. Both differences are statistically significant in paired $t$-tests across trajectories on which both policies decide on an LC. Gain sensitivity is more evident in decision timing and frequency (Figs.~\ref{fig:test_policy}e, f). On the same trajectories, gain-seeking policies decide on more LCs than gain-conservative policies. Under risk-conservative conditioning, gain-seeking policies also decide earlier, with 47\% of LCs decided by $t_{decision}$ compared with 38\% for the gain-conservative policy. Thus, the factorized MoE distinguishes the intended decision tendencies, consistent with the empirical patterns in Figs.~\ref{fig:scatter} and~\ref{fig:empirical}. The LC-prediction performance is reported in~\ref{sec:appendix_model} for reference.

\section{Traffic consequences of AV lane-changing policies} \label{sec:simulation_experiment}
This section evaluates the six AV LC policies in SUMO under a ring-road simulation and examines their effects on LC behavior, traffic-level stability, safety, and efficiency.

\subsection{Simulation setup}
The experiments are conducted on a 1-km two-lane ring road in SUMO. A closed ring road is used because it keeps the vehicle population fixed, so that traffic density can be controlled directly without boundary inflow, outflow, or geometric bottlenecks. Disturbances induced by LCs also remain within the system and continue to interact with subsequent traffic, which allows their propagation and accumulation to be observed. Ring-road settings have accordingly been widely used to study the formation of stop-and-go waves without bottlenecks and their mitigation by AVs~\citep{sugiyama2008traffic, stern2018dissipation}. With no merges, lane drops, or route constraints, the differences among policies can be attributed to discretionary LC decisions. A single slower vehicle is introduced to create a persistent incentive for discretionary LC, while traffic density is varied to represent different traffic conditions. The simulated traffic consists of HDVs and AVs, with the AV penetration rate specified for each scenario. Each simulation includes a 30-s warm-up period followed by a 600-s analysis period. For each traffic condition and LC policy, 40 independent replications are conducted to account for simulation variability and support paired comparisons. Each replication uses a different random seed for the initial vehicle positions.

Longitudinal motion is modeled using the intelligent driver model (IDM) for both HDVs and AVs~\citep{treiber2000congested}. The parameter values are summarized in Table~\ref{tab:idm_parameters}. Because empirical AV car-following characteristics vary across vehicle systems and operating conditions, these parameters are not intended to reproduce a particular commercial AV. Instead, they are selected within ranges reported in previous studies of mixed human-driven and automated traffic, with AVs assigned shorter desired time headways and minimum gaps than HDVs~\citep{chung2024gap, zhang2025learning, karbasi2024investigating, karbasi2025joint}.

\begin{table}[!htbp]
    \caption{IDM parameter values used for the longitudinal dynamics of HDVs and AVs in the simulation experiments.}\label{tab:idm_parameters}
    \centering
    \begin{tabular}{lcc}\hline
        Parameter & Human-driven vehicle & Automated vehicle  \\\hline
        Desired speed $v_0$ (m/s) & 18.1 & 18.1 \\
        Time headway $T$ (s) & 1.6 & 1.1 \\
        Minimum gap $g_0$ (m) & 2.5 & 2.2 \\
        Maximum acceleration $a$ (m/s$^2$) & 2.5 & 2.5 \\
        Comfortable deceleration $b$ (m/s$^2$) & 4.5 & 5.0 \\\hline
    \end{tabular}
\end{table}

For lateral motion, HDVs retain SUMO's native SL2015 LC behavior~\citep{erdmann2014lane, semrau2016simulation}. For AVs, discretionary LC initiation is instead determined by one of the six policies developed in the preceding sections: the deterministic rule-based model, the pooled human-referenced model, or one of the four gain--risk-conditioned policies generated by the factorized MoE model.

The AV LC policies are implemented through SUMO's Traffic Control Interface (TraCI). The rule-based policy issues an LC request when its predefined incentive and safety conditions are satisfied, whereas the pooled and factorized models issue a request when the predicted LC probability crosses the decision threshold. Once a request is issued, SUMO handles the continuous lateral maneuver using the SL2015 model. To prevent immediate successive or reverse lane changes, a common 5-s post-LC cooldown is imposed on all AVs.

\subsection{Performance measures} \label{sec:performance_measures}

The policies are evaluated in terms of LC behavior, stability, safety, and efficiency (Table~\ref{tab:measures}). For stability, safety, and efficiency, an LC-level measure captures the local impact of each LC on the immediate target-lane follower, and a traffic-level measure captures the cumulative impact over the analysis period.

\textit{LC behavior.} LC behavior is characterized by the conditions under which LCs are initiated and by LC frequency. The conditions at LC initiation are described by the gain and risk indices (Eqs.~\ref{eq:gain}, \ref{eq:risk}) over the 1~s preceding each LC request. LC frequency is reported per AV. To examine LC decisions independently of their effects on subsequent traffic states, a common-state experiment is conducted, in which LC requests are recorded but not executed, so that all policies are queried on identical traffic states.

\textit{Stability.} The local disturbance is measured by the maximum speed reduction of the target-lane follower within 5~s after LC initiation.

\begin{equation} \label{eq:speed_drop}
D = \max\left\{0,\;v_{TF}(t_{start})-\min_{0\leq\tau\leq5}v_{TF}(t_{start}+\tau)\right\}.
\end{equation}

At the traffic level, the acceleration root mean square (RMS) of each vehicle summarizes longitudinal speed adjustments over the analysis period and is averaged across vehicles.

\textit{Safety.} LC-related braking demand is measured at $t_{start}$ using the deceleration rate to avoid collision (DRAC),

\begin{equation} \label{eq:drac}
\mathrm{DRAC}
=\max \left\{ \frac{[(v_S -v_{TL})_+]^2}{2g_S}, \frac{[(v_{TF} -v_S)_+]^2}{2g_{TF}} \right\}
\end{equation}

\noindent where $(\cdot)_+=\max(\cdot,0)$. At the traffic level, TTC is calculated for every vehicle with respect to its current leader, so that it reflects the car-following margins created by LCs. The minimum TTC of each vehicle over the analysis period is averaged across vehicles. 

\textit{Efficiency.} The local efficiency loss is measured by the net distance loss of the target-lane follower within 5~s after LC initiation, relative to maintaining its speed at $t_{start}$:

\begin{equation} \label{eq:distance_loss}
S=\int_0^5\left\{v_{TF}(t_{start})-v_{TF}(t_{start}+\tau)\right\}\,\mathrm{d}\tau,
\end{equation}

\noindent where subsequent speed increases can offset reductions or produce negative values. At the traffic level, network flow is estimated as

\begin{equation} \label{eq:flow}
\bar q=T^{-1}\int_0^T k(t)\bar v(t)\,\mathrm{d}t,
\end{equation}

\noindent where $T=600$~s, $k(t)$ is the vehicle density across both lanes and $\bar v(t)$ is network mean speed.

\begin{table}[!htbp]
    \caption{Performance measures.}\label{tab:measures}
    \resizebox{\textwidth}{!}{%
    \centering
    \small
    \begin{tabular}{lllll}\hline
    Domain & Measure & Level & Unit & Definition \\\hline
    LC behavior & Gain and risk indices & LC & m/s, s & Eqs.~\ref{eq:gain}, \ref{eq:risk}; 1~s before each LC request \\
     & LC frequency & Traffic & count/AV & Completed LCs or requests \\
    Stability & Maximum follower speed reduction & LC & m/s & Eq.~\ref{eq:speed_drop}; immediate target-lane follower \\
     & Acceleration RMS & Traffic & m/s$^2$ & Per vehicle over the analysis period \\
    Safety & Maximum LC DRAC & LC & m/s$^2$ & Eq.~\ref{eq:drac}; at $t_{start}$ \\
     & Minimum TTC & Traffic & s & Per vehicle, with respect to the current leader \\
    Efficiency & Net follower distance loss & LC & m & Eq.~\ref{eq:distance_loss}; immediate target-lane follower \\
     & Network flow & Traffic & veh/h & Eq.~\ref{eq:flow}; both lanes \\\hline
    \end{tabular}%
}
\begin{minipage}{\textwidth}
\footnotesize
\textit{Note:} LC-level measures are averaged across completed AV LCs within each replication, and traffic-level measures across vehicles or over time. LC events are included only when the target-lane follower is identified at the LC request and its trajectory is available from 2~s before to 5~s after $t_{start}$.
\end{minipage}
\end{table}

\subsection{Results} \label{sec:results}

Representative results are shown at 20\% AV penetration and 60 veh/km/lane (vpkpl), representing congested conditions. Because the ring road has a fixed vehicle population, the demand setting corresponds directly to traffic density.

\subsubsection{Lane-changing behavior} \label{sec:lc_behavior}
\begin{figure}[!htbp]
    \centering
    \includegraphics[width=0.85\textwidth]{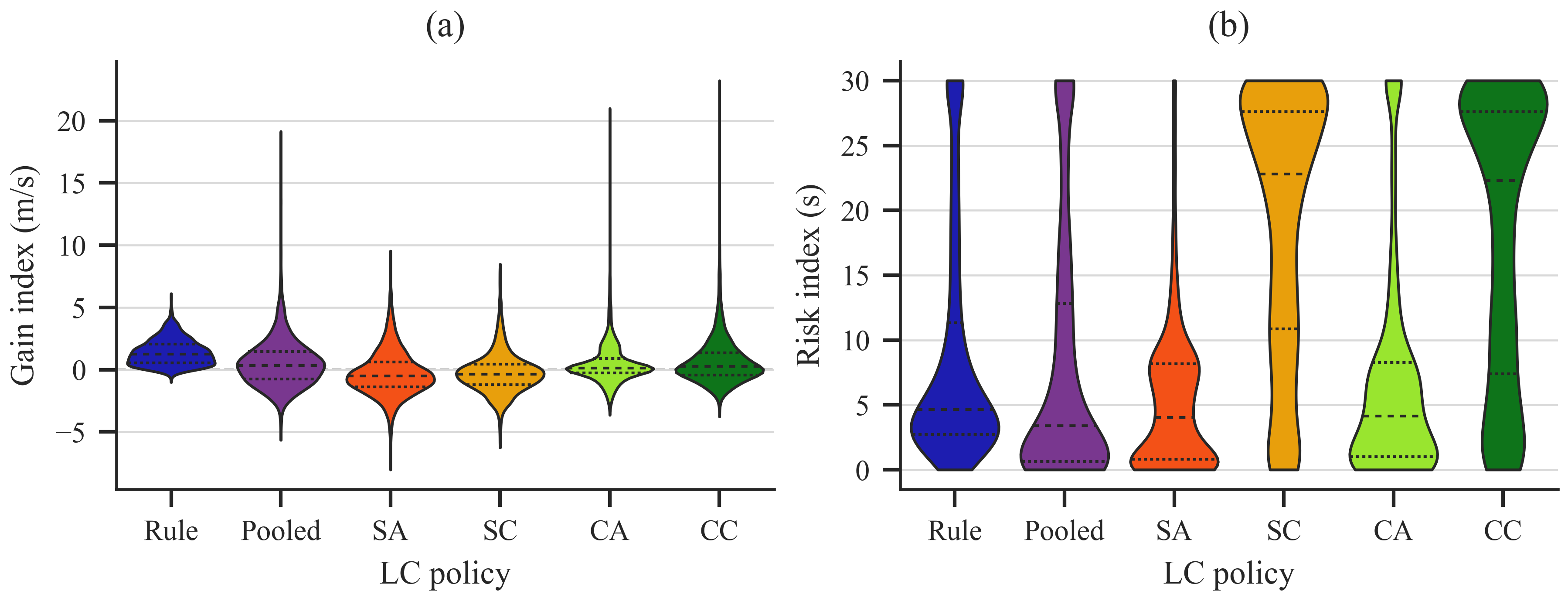}
    \caption{Gain- and risk-index distributions for completed AV LCs at 60 vpkpl and 20\% AV penetration: (a) gain index and (b) risk index. Violin widths represent the observation density and the horizontal lines mark the 25th, 50th, and 75th percentiles.}
    \label{fig:behavior}
\end{figure}

Fig.~\ref{fig:behavior} shows the gain and risk indices of completed AV LCs. The risk-conservative policies (SC and CC) initiate LCs under substantially larger TTC margins than the risk-accepting policies (SA and CA). The gain-seeking policies (SA and SC) initiate LCs under smaller speed advantages than the gain-conservative policies (CA and CC), with median gain indices below zero. The rule-based policy initiates LCs almost exclusively under positive speed advantages, consistent with its predefined speed conditions, whereas the pooled policy initiates LCs under the smallest TTC margins among all policies. Thus, the behavioral differences observed on the test set (Section~\ref{sec:model_eval}) are retained in simulation, more clearly for risk tolerance than for gain sensitivity.

\begin{figure}[!htbp]
    \centering
    \includegraphics[width=0.85\textwidth]{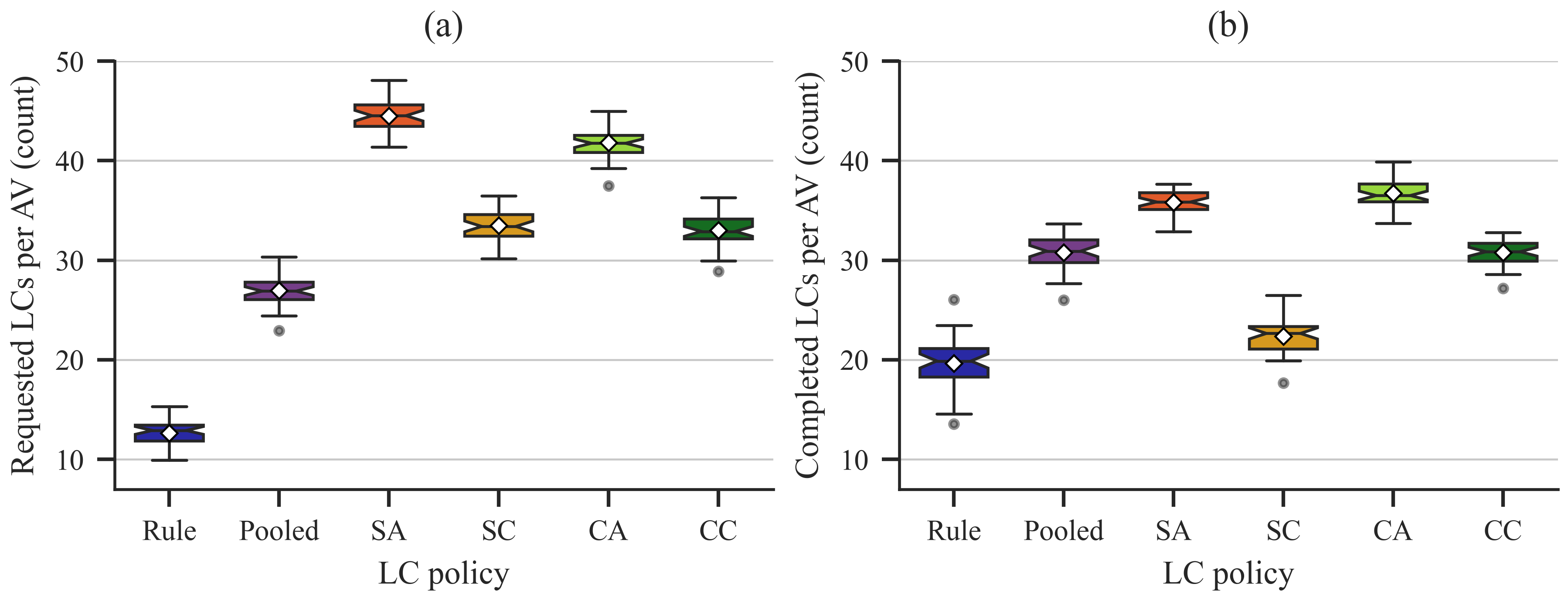}
    \caption{LC frequency at 60 vpkpl and 20\% AV penetration: (a) LC requests without maneuver execution under common traffic states and (b) completed LCs under closed-loop simulation.}
    \label{fig:LC}
\end{figure}

Fig.~\ref{fig:LC}a shows LC requests under identical traffic states. Risk-accepting policies issue more requests than their risk-conservative counterparts, and gain-seeking policies issue more requests than gain-conservative ones, consistent with the behavioral labels. The difference between SC and CC is small (about 1.5\%), but consistent across matched replications (paired $t$-test, adjusted $p<0.001$). Because AVs remain in their lanes in this experiment, the request counts are not directly comparable with the completed LCs under closed-loop simulation.

Completed LCs under closed-loop simulation (Fig.~\ref{fig:LC}b) retain the risk-related ordering but not the gain-related one. CA completes slightly more LCs than SA, and CC considerably more than SC. In closed-loop simulation, each completed LC changes the subsequent traffic states and LC opportunities, so completed LCs depend on traffic feedback as well as on the decision tendency of each policy. The rule-based policy completes the fewest LCs, as its speed and gap conditions must be satisfied simultaneously, and the pooled policy completes as many LCs as CC. Additional statistics on LC requests and completion are provided in~\ref{sec:appendix_lc}.

\subsubsection{Stability} \label{sec:stability}
\begin{figure}[!htbp]
    \centering
    \includegraphics[width=0.85\textwidth]{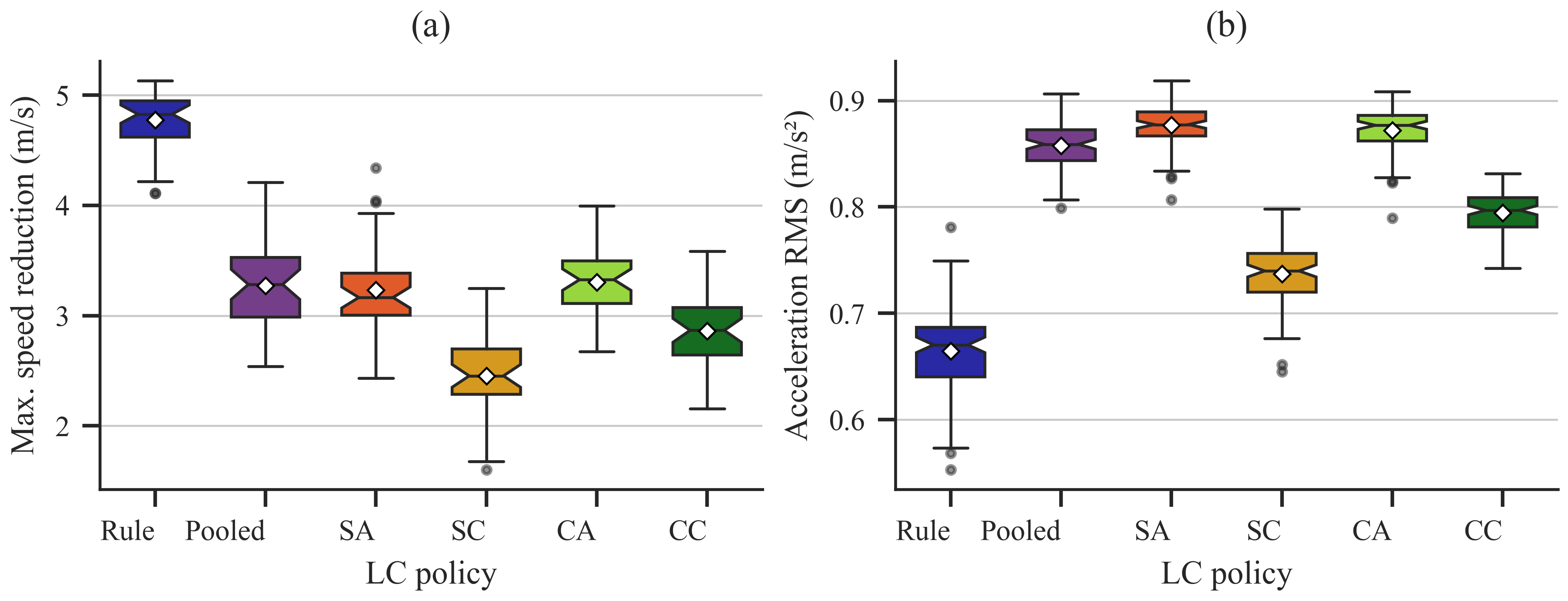}
    \caption{Stability measures at 60 vpkpl and 20\% AV penetration rate: (a) maximum speed reduction of the immediate target-lane follower within a 5-s window following an LC and (b) mean vehicle acceleration RMS.}
    \label{fig:stability}
\end{figure}

Fig.~\ref{fig:stability} compares the local disturbance caused by LCs and traffic-wide acceleration activity under congestion. The rule-based policy produces the largest maximum speed reduction of the immediate target-lane follower (Fig.~\ref{fig:stability}a), whereas SC produces the smallest, followed by CC. Because the rule-based policy changes lanes under positive speed advantages (Fig.~\ref{fig:behavior}a), the subject vehicle is more likely to enter a faster lane, where the target-lane follower must make a larger speed adjustment. SC, which initiates LCs under small speed advantages and large TTC margins, produces the smallest disturbance. The risk-related differences are consistent with the empirical observations in Fig.~\ref{fig:empirical}, where risk-accepting LCs were associated with larger follower speed reductions. The pooled policy produces disturbances comparable to those of SA and CA.

\begin{figure}[!htbp]
    \centering
    \includegraphics[width=0.95\textwidth]{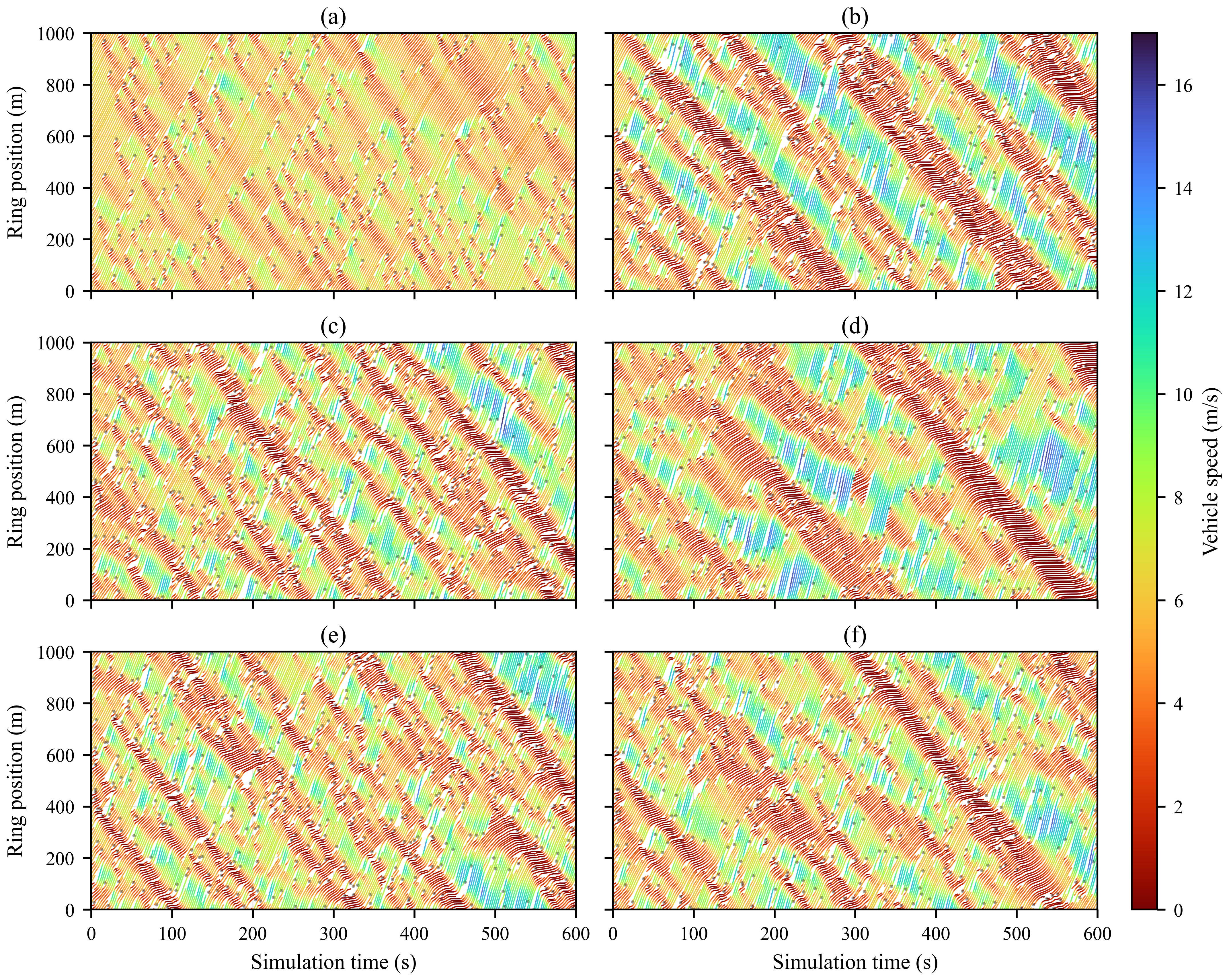}
    \caption{Representative time--space diagrams at 60 vpkpl and 20\% AV penetration: (a) Rule-based, (b) Pooled, (c) SA, (d) SC, (e) CA, and (f) CC.}
    \label{fig:trajectory}
\end{figure}

At the traffic level, however, the rule-based policy yields the lowest acceleration RMS (Fig.~\ref{fig:stability}b), followed by SC and CC. Although each rule-based LC imposes a large disturbance, the rule-based policy completes the fewest LCs (Fig.~\ref{fig:LC}b) and executes them only under clear speed advantages. In the time--space diagrams (Fig.~\ref{fig:trajectory}), it keeps congested traffic as a relatively homogeneous slow flow, whereas the human-referenced policies produce backward-propagating stop-and-go waves. Traffic stability thus depends not only on the disturbance of each LC but also on how often and under which conditions LCs are initiated. The pooled policy illustrates this most clearly. It completes as many LCs as CC, but its larger disturbances result in acceleration RMS comparable to those of SA and CA. The pooled policy, which represents average human LC behavior, therefore lies near the least favorable end of the conditioned policies, not in the middle.

\subsubsection{Safety}
\begin{figure}[!htbp]
    \centering
    \includegraphics[width=0.85\textwidth]{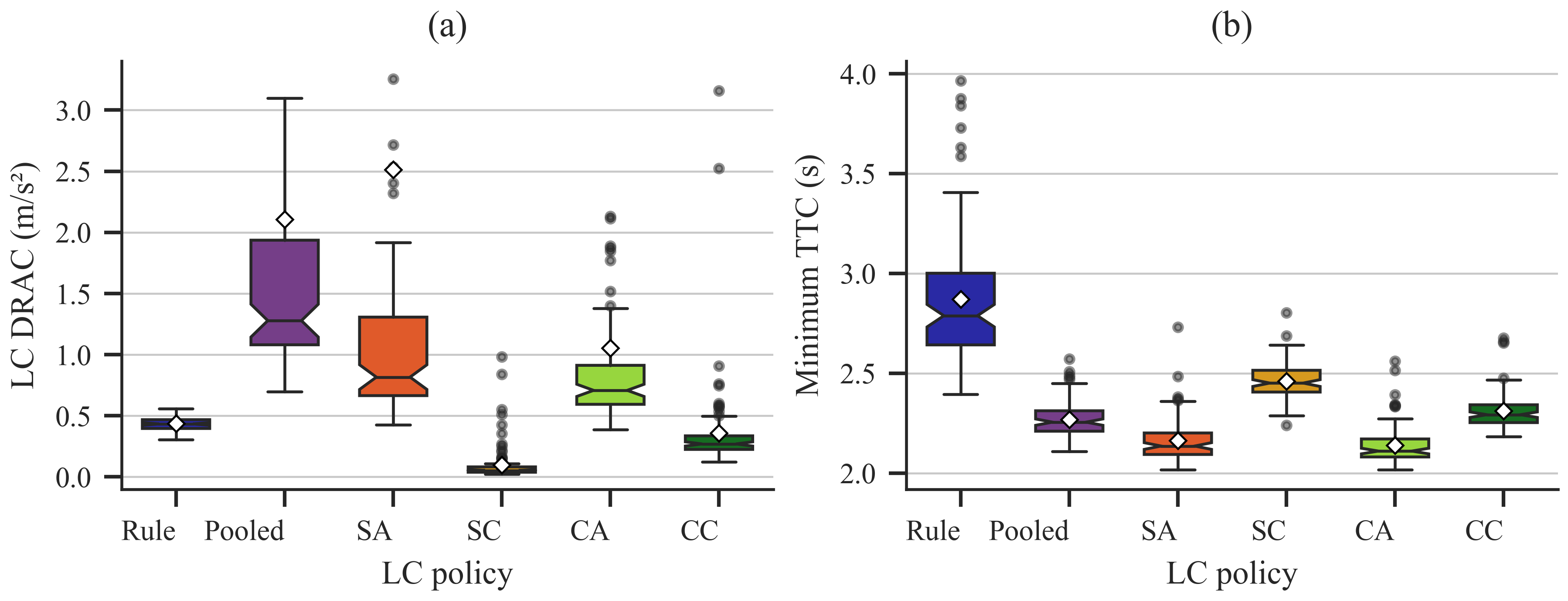}
    \caption{Safety measures at 60 vpkpl and 20\% AV penetration rate: (a) mean maximum LC DRAC and (b) mean vehicle minimum TTC.}
    \label{fig:safety}
\end{figure}

Fig.~\ref{fig:safety} compares LC-related braking demand and traffic-level minimum TTC. LC DRAC follows the expected pattern of risk conditioning (Fig.~\ref{fig:safety}a). SC and CC maintain low DRAC, whereas CA and SA produce higher values. The pooled policy exhibits the highest median DRAC, greater than that of SA, consistent with its smallest TTC margins at LC initiation (Fig.~\ref{fig:behavior}b). The rule-based policy exhibits a lower median DRAC, between those of CA and CC.

At the traffic level, SA and CA exhibit smaller minimum TTC than SC and CC (Fig.~\ref{fig:safety}b), indicating that the safety margin accepted at LC initiation is reflected in the subsequent car-following margins of the traffic stream. As with stability, traffic-level safety also depends on LC frequency. The rule-based policy maintains the largest minimum TTC, although it initiates LCs under TTC margins comparable to those of the pooled, SA, and CA policies. The pooled policy, despite its highest braking demand per LC, lies between the risk-accepting and risk-conservative policies, close to CC, with which it shares the same LC frequency.

\subsubsection{Efficiency}
\begin{figure}[!htbp]
    \centering
    \includegraphics[width=0.85\textwidth]{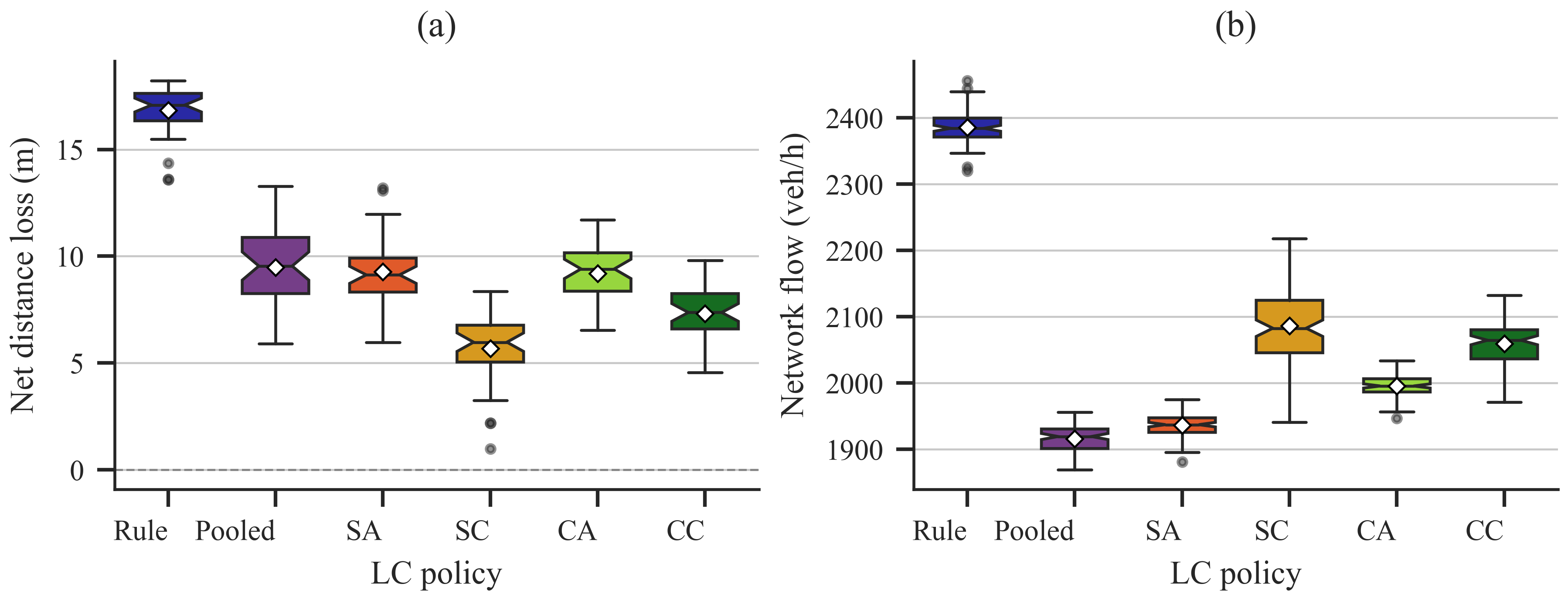}
    \caption{Efficiency measures at 60 vpkpl and 20\% AV penetration rate: (a) mean net distance loss of immediate target-lane follower within a 5-s window following an LC and (b) mean network flow.}
    \label{fig:efficiency}
\end{figure}

Fig.~\ref{fig:efficiency} compares local and traffic-level efficiency. The rule-based policy imposes the largest net distance loss on the immediate target-lane follower (Fig.~\ref{fig:efficiency}a), following the same pattern as the speed reduction (Fig.~\ref{fig:stability}a). At the traffic level, however, it produces the highest network flow (Fig.~\ref{fig:efficiency}b). Among the human-referenced policies, SC and CC maintain higher flow than CA, SA, and the pooled policy.

As with stability, LC frequency alone does not explain these differences. The rule-based policy and SC complete similar numbers of LCs (Fig.~\ref{fig:LC}b), yet the rule-based policy achieves approximately 300~veh/h higher flow. Similarly, the pooled and CC policies complete the same number of LCs, yet the pooled policy yields the lowest flow among all policies. Traffic efficiency therefore depends on both the number of LCs and the conditions under which they are initiated.

\subsubsection{Individual and joint effects of gain and risk conditioning}
To examine how gain and risk conditioning contribute individually and jointly to traffic performance, factorial contrasts among the four conditioned policies are evaluated. Specifically, we quantify the average effect of changing risk conditioning while holding gain conditioning fixed ($\Delta_R$), the average effect of changing gain conditioning while holding risk conditioning fixed ($\Delta_G$), and whether the effect of risk conditioning depends on gain conditioning ($\Delta_{GR}$):
\begin{align}
\Delta_R &= \frac{(Y_{SA}-Y_{SC})+(Y_{CA}-Y_{CC})}{2},\\
\Delta_G &= \frac{(Y_{SA}-Y_{CA})+(Y_{SC}-Y_{CC})}{2},\\
\Delta_{GR} &= (Y_{SA}-Y_{SC})-(Y_{CA}-Y_{CC}).
\end{align}

\noindent where $Y_P$ denotes the performance measure under policy $P$. Each contrast is calculated within each matched replication and tested against zero using a one-sample $t$-test. To account for multiple testing, the resulting $p$-values are adjusted using the Holm procedure~\citep{holm1979simple}.

Risk conditioning produces significant differences in all measures (Table~\ref{tab:policy_contrasts}). Averaged over gain conditioning, risk-accepting policies produce larger follower disturbances, greater acceleration activity, smaller TTC margins, and lower network flow. Gain-conditioning differences are smaller and not significant for LC DRAC or flow, consistent with the smaller separation of gain conditioning on the test set (Section~\ref{sec:model_eval}). Where significant, gain-seeking policies produce smaller follower disturbances, lower acceleration RMS, and larger TTC margins, consistent with their LCs being initiated under smaller speed advantages (Fig.~\ref{fig:behavior}a).

Significant interactions indicate that the two dimensions do not act additively. The risk-related difference is larger under gain-seeking conditioning for all measures except LC DRAC, which is dominated by a few extreme events and varies widely across replications. In network flow, risk acceptance reduces flow by about 154~veh/h (7\%) under gain-seeking conditioning (SA--SC) but by about 61~veh/h (3\%) under gain-conservative conditioning (CA--CC). As a result, SA yields lower flow than CA, whereas SC yields higher flow than CC, even though the average gain-related difference is not significant. Gain sensitivity thus affects traffic efficiency mainly in combination with risk tolerance.

\begin{table*}[!htbp]
\centering
\caption{Average gain- and risk-related policy contrasts and their interaction at 60 vpkpl and 20\% AV penetration, based on 40 matched simulation replications.}
\label{tab:policy_contrasts}
\scriptsize
\setlength{\tabcolsep}{4pt}
\renewcommand{\arraystretch}{1.08}
\begin{tabular*}{\textwidth}{@{\extracolsep{\fill}}lllrrr@{}}
\toprule
Domain & Metric & Effect & Estimate & 95\% CI & Adjusted $p$ \\
\midrule
Stability & Maximum follower speed reduction (m/s) & Risk & $0.613$ & [$0.497$, $0.729$] & \textbf{$<0.001$} \\
 &  & Gain & $-0.239$ & [$-0.337$, $-0.142$] & \textbf{$<0.001$} \\
 &  & Interaction & $0.334$ & [$0.102$, $0.567$] & \textbf{$0.024$} \\
 & Mean vehicle acceleration RMS (m/s$^2$) & Risk & $0.108$ & [$0.101$, $0.114$] & \textbf{$<0.001$} \\
 &  & Gain & $-0.027$ & [$-0.032$, $-0.021$] & \textbf{$<0.001$} \\
 &  & Interaction & $0.065$ & [$0.052$, $0.077$] & \textbf{$<0.001$} \\

\midrule
Safety & Mean maximum LC DRAC (m/s$^2$) & Risk & $1.037$ & [$0.444$, $1.631$] & \textbf{$0.006$} \\
 &  & Gain & $-0.279$ & [$-0.889$, $0.332$] & $0.723$ \\
 &  & Interaction & $-0.182$ & [$-1.368$, $1.005$] & $0.758$ \\
 & Mean vehicle minimum TTC (s) & Risk & $-0.225$ & [$-0.247$, $-0.203$] & \textbf{$<0.001$} \\
 &  & Gain & $0.091$ & [$0.066$, $0.115$] & \textbf{$<0.001$} \\
 &  & Interaction & $-0.131$ & [$-0.168$, $-0.093$] & \textbf{$<0.001$} \\
 
\midrule
Efficiency & Net follower distance loss (m) & Risk & $2.740$ & [$2.255$, $3.225$] & \textbf{$<0.001$} \\
 &  & Gain & $-0.769$ & [$-1.155$, $-0.383$] & \textbf{$0.002$} \\
 &  & Interaction & $1.709$ & [$0.697$, $2.721$] & \textbf{$0.008$} \\
 & Mean network flow (veh/h) & Risk & $-107.751$ & [$-118.543$, $-96.959$] & \textbf{$<0.001$} \\
 &  & Gain & $-9.947$ & [$-19.800$, $-0.093$] & $0.144$ \\
 &  & Interaction & $-92.783$ & [$-117.368$, $-68.199$] & \textbf{$<0.001$} \\

\bottomrule
\end{tabular*}
\vspace{3pt}
\begin{minipage}{\textwidth}
\scriptsize
\textit{Note:} Positive risk contrasts indicate larger values under risk-accepting than risk-conservative policies, averaged over gain conditioning; positive gain contrasts indicate larger values under gain-seeking than gain-conservative policies, averaged over risk conditioning. Confidence intervals are unadjusted, two-sided 95\% $t$ intervals for the mean contrasts. $p$-values are from two-sided one-sample $t$-tests on replication-level contrasts, Holm-adjusted across all 18 tests, with adjusted $p<0.05$ shown in bold.
\end{minipage}
\end{table*}

These gain--risk differences are not specific to the representative condition (\ref{sec:appendix_sensitivity}). At densities beyond capacity, SC and CC maintain higher flow than SA and CA, and the gain--risk interaction in flow remains negative above 20~vpkpl and at all tested AV penetration rates. In contrast, the interactions in acceleration RMS and minimum TTC vanish under heavy congestion or high AV penetration, indicating that the gain--risk combination continues to affect efficiency after its effects on acceleration activity and TTC have disappeared.

\subsubsection{Speed-advantage gating} \label{sec:gated_policy}
\begin{figure}[!htbp]
    \centering
    \includegraphics[width=0.6\textwidth]{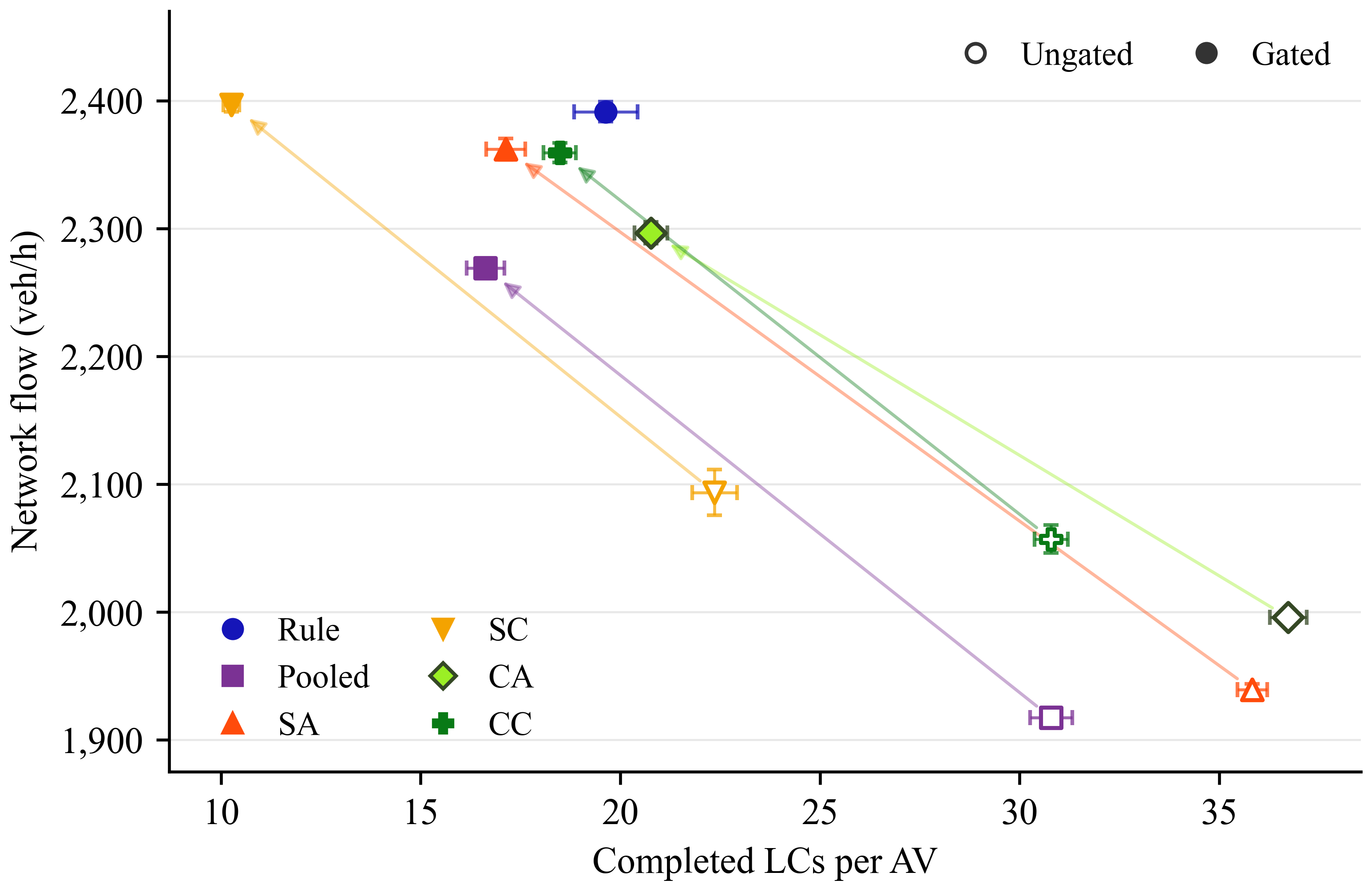}
    \caption{Completed LCs and network flow with and without the positive speed-advantage requirement at 60 vpkpl and 20\% AV penetration. Arrows connect ungated and gated policies.}
    \label{fig:gated_flow}
\end{figure}

Unlike the rule-based policy, the human-referenced policies initiate 40--64\% of LCs with a negative gain index (Fig.~\ref{fig:behavior}a). To examine whether the positive speed-advantage requirement improves their traffic consequences, each human-referenced policy is gated to issue an LC request only when the speed advantage has remained non-negative over the preceding 1~s. Gating reduces completed LCs and increases network flow under all human-referenced policies by 300--420~veh/h (Fig.~\ref{fig:gated_flow}). Gated SC reaches flow comparable to that of the rule-based policy with about half as many completed LCs, and gated SA and CC approach it. The increase is not explained by fewer LCs alone: the gated pooled policy completes fewer LCs than the rule-based policy yet yields about 120~veh/h lower flow. Thus, adopting only the speed-advantage requirement of the rule-based policy substantially improves the efficiency of the human-referenced policies.

\subsection{Discussion}
The results show that the traffic consequences of an AV LC policy cannot be characterized in isolation by how often LCs occur or by how strongly each LC disturbs its immediate follower. The rule-based policy produces the largest local disturbances, yet achieves the best traffic stability and efficiency. Conversely, policies with the same LC frequency, such as the pooled and CC policies, differ substantially in stability and efficiency. Therefore, traffic-level outcomes depend on both LC frequency and the conditions under which LCs are initiated, consistent with previous evidence that a single discretionary LC can affect multiple following vehicles over an extended period~\citep{he2022impact, hou2026quantification}. Evaluating LC decisions through their consequences for both neighboring vehicles and the broader traffic system is aligned with the Drivership perspective.

Of the two behavioral dimensions, risk tolerance is the primary determinant of traffic performance, whereas gain sensitivity matters mainly through interactions with risk tolerance. Risk conditioning exhibits consistent differences in stability, safety, and efficiency under congestion, while gain conditioning modifies these differences in a traffic-dependent manner. This asymmetry may partly reflect the greater separation of risk-conditioned groups in the empirical data (Fig.~\ref{fig:scatter}), but is also consistent with the direct role of gap acceptance in determining the disturbances imposed on target-lane followers. Further, policy differences that become indistinguishable in TTC-based safety at high AV penetration can still produce substantial differences in network flow. The consequences of a gain--risk combination therefore cannot be inferred from each dimension separately or from a single performance measure.

The pooled policy does not reliably produce intermediate traffic outcomes. It lies near the least favorable end of the conditioned policies in stability and between them in safety, but yields the lowest flow among all policies. This reflects a limitation of learning from pooled decisions. Drivers with different tendencies decide under different conditions. Without conditioning information, these differences offset each other, while cues common to all drivers become dominant. One such cue is the post-decision reaction: in the training data, TTC decreases after the decision while gaps remain similar. The pooled model can learn small TTC as a cue of the decision and initiates LCs under smaller TTC margins than even the risk-accepting policies (Fig.~\ref{fig:behavior}b), which an average of the conditioned tendencies would not produce. Its weaker LC-prediction performance (\ref{sec:appendix_model}) is consistent with the same limitation. Aggregate human-referenced behavior is therefore not a neutral default for AV design. Human-referenced AV design should selectively incorporate behavioral tendencies based on their traffic consequences rather than imitate aggregate human behavior.

These findings suggest that conservative gap acceptance offers a promising direction for AV LC policy design. The choice of gain conditioning, in contrast, depends on the accompanying risk tendency. Gain-seeking conditioning reduces efficiency when combined with risk acceptance but slightly improves it when combined with risk-conservative gap acceptance.

The rule-based policy offers additional insight for AV design. By requiring a clear speed advantage and sufficient gaps, the policy restricts disruptive discretionary LCs under congestion. However, overly restrictive behavior may reduce user acceptance when LCs appear beneficial and may encourage driver takeovers, potentially introducing disturbances through other channels. An alternative is to incorporate only an explicit speed-advantage requirement into human-referenced LC policies. This improves traffic flow under all human-referenced policies and, combined with risk-conservative gap acceptance, reaches the efficiency of the rule-based policy (Section~\ref{sec:gated_policy}). This illustrates how selected elements of rule-based decision-making can complement human-referenced LC policies. Human-referenced conditioning can set the gap-acceptance tendency, while the speed-advantage requirement admits LCs that appear beneficial, without suppressing LCs that drivers would expect. As AV LC policies become increasingly data-driven, such explicit requirements offer a transparent way to adjust learned behavior: a single verifiable condition substantially improved traffic efficiency without retraining the human-referenced models.

Several limitations should be noted. First, the fixed conditioned policies do not represent context-dependent changes in human driving tendencies. Second, simulated LC frequencies (1.96--3.67 LCs per AV per minute) exceed the observed rate in I-24 MOTION (0.816 LCs per vehicle per minute). This discrepancy may reflect the LC-centered training data and frequent discretionary LC opportunities in the ring-road simulation. Thus, the findings primarily support relative comparisons among policies rather than predictions of absolute LC frequencies. Finally, the simplified two-lane ring-road setting limits generalization to more complex traffic environments.

\section{Conclusion} \label{sec:conclusion}
This study examined how the behavioral assumptions embedded in AV discretionary LC policies translate into consequences for surrounding vehicles and traffic-level stability, safety, and efficiency. A factorized MoE framework was developed to represent gain sensitivity and risk tolerance as distinct behavioral dimensions and to evaluate their individual and joint effects against an aggregate human-referenced model and a deterministic rule-based reference. The results demonstrate that these behavioral dimensions have different and interacting effects on traffic performance, with risk conditioning producing more consistent differences in stability, safety, and efficiency under congestion. Importantly, traffic-level outcomes cannot be inferred from LC frequency or immediate local disturbances alone, as they also depend on the conditions under which LCs are initiated. Moreover, the pooled human-referenced policy does not necessarily produce intermediate traffic outcomes among the conditioned policies. In addition, adopting only the speed-advantage requirement of the rule-based policy substantially improves the efficiency of the human-referenced policies, suggesting that explicit rules can complement learned LC policies. These findings highlight the limitations of treating aggregate human behavior as a single reference for AV design. More broadly, the study shifts the question from whether AVs should imitate human drivers to which human-referenced behavioral tendencies should be incorporated into AV decision policies and with what consequences for traffic.

\section*{Acknowledgment}
This work is supported by the U.S. National Science Foundation through Awards CMMI 2129765 and CMMI 2532262.

\section*{Declaration of competing interest}
The authors declare that they have no known competing financial interests or personal relationships that could have appeared to influence the work reported in this paper.

\section*{CRediT authorship contribution statement}
\textbf{Yongju Kim}: Conceptualization, Formal analysis, Methodology, Visualization, Writing--original draft. \textbf{Wissam Kontar}: Conceptualization, Methodology, Writing--original draft. \textbf{Xinzhi Zhong}: Conceptualization. \textbf{Sikai Chen}: Conceptualization. \textbf{Soyoung Ahn}: Conceptualization, Methodology, Writing--original draft.

\section*{Declaration of generative AI and AI-assisted technologies in the writing process}
The authors acknowledge the use of AI-assisted tools (ChatGPT and Claude) for language editing and grammar refinement during manuscript preparation. No AI tools were used to generate original scientific content or draw research conclusions. The authors take full responsibility for the integrity and originality of the manuscript.

\counterwithin{equation}{section}
\counterwithin{table}{section}
\counterwithin{figure}{section}
\renewcommand\theequation{\thesection.\arabic{equation}}
\renewcommand\thetable{\thesection.\arabic{table}}
\renewcommand{\thefigure}{\Alph{section}.\arabic{figure}}

\appendix
\renewcommand{\thesubsection}{\Alph{section}.\arabic{subsection}}
\section{Sensitivity of the rule-based model} \label{sec:appendix_rule}
The rule-based LC model depends on the minimum time-headway parameters, $h_S=h_{TF}$, and the standstill gap, $g_0$. Trajectory-based calibration yielded a minimum observed headway of $0.482$~s, a median of $1.623$~s, and a standstill gap of $1.847$~m. Previous studies have also used values around $h_S=h_{TF}=1$~s~\citep{wang2016model} and $g_0=2.0$~m~\citep{bang2020analysis}. To examine the sensitivity of the rule-based policy, we vary $h_S=h_{TF}$ from $0.1$ to $1.1$~s and consider $g_0=1$ and $2$~m under 30 and 60 vpkpl at a 20\% AV penetration rate.

\begin{figure}[!htbp]
    \centering
    \includegraphics[width=0.99\textwidth]{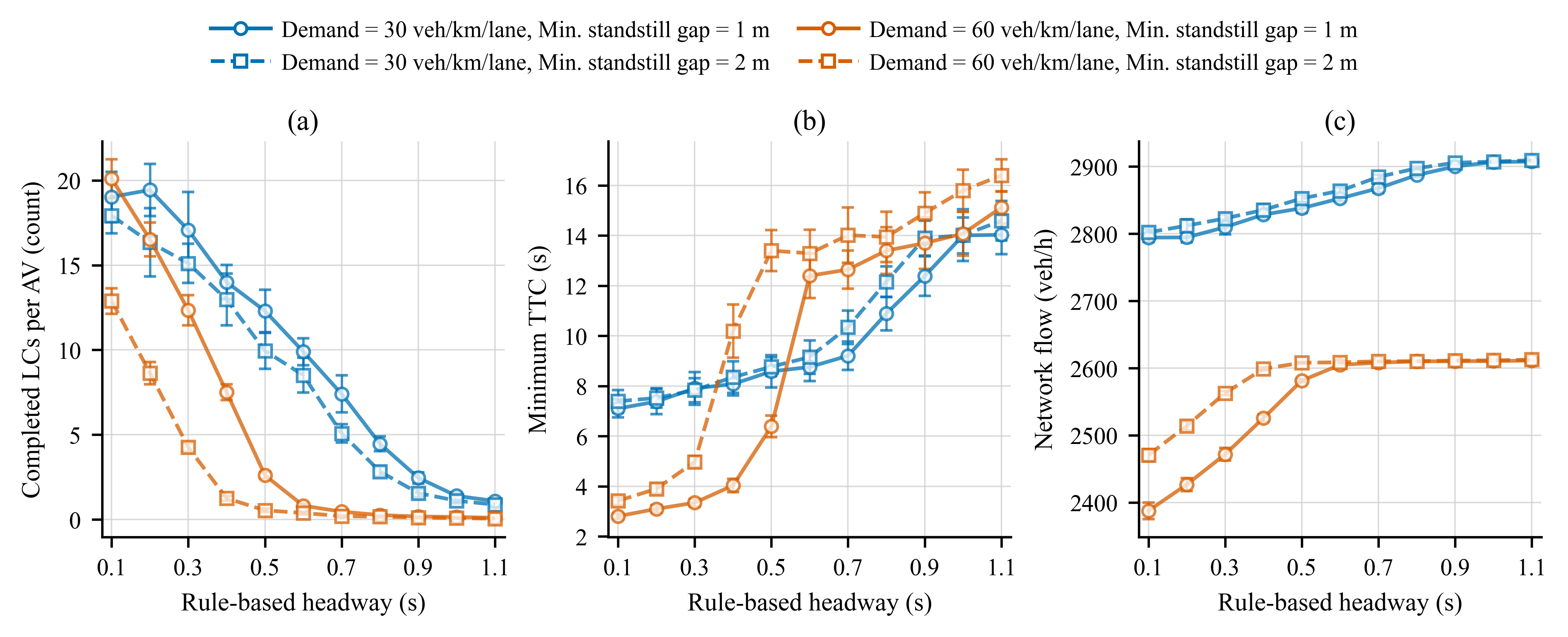}
    \caption{Sensitivity of the rule-based policy to minimum time headway and standstill gap at 20\% AV penetration under 30 and 60 vpkpl: (a) completed LCs per AV; (b) mean vehicle minimum TTC; and (c) mean network flow. Error bars indicate 95\% confidence intervals across simulation replications.}
    \label{fig:rule_sensitivity}
\end{figure}

As shown in Fig.~\ref{fig:rule_sensitivity}a, LC frequency decreases as the headway requirement increases, particularly under congestion. A larger standstill gap further reduces LCs, with most discretionary LCs suppressed at headways above approximately $0.6$~s under congestion. The AV car-following model uses a desired time headway of $1.1$~s; thus, when the rule requires temporal margins of more than roughly half of this value ($0.55$~s) to both the target-lane leader and follower, the combined lead--lag requirement becomes difficult to satisfy in dense traffic. Minimum TTC increases as LCs are suppressed, rising sharply under congestion once the headway requirement exceeds about $0.5$~s (Fig.~\ref{fig:rule_sensitivity}b). Under congestion, network flow increases as LC frequency decreases and approaches a plateau once most LCs are suppressed (Fig.~\ref{fig:rule_sensitivity}c). At 30 vpkpl, flow changes more gradually with the headway requirement and is insensitive to the standstill gap. These results show that the rule-based policy is sensitive to its gap requirements and associated LC frequency under congestion.

\section{Model architecture and predictive performance} \label{sec:appendix_model}
Table~\ref{tab:training} summarizes the architecture and training settings of the pooled and factorized MoE models.

\begin{table}[!htbp]
    \caption{Architecture and training settings of the pooled and factorized MoE LC decision models.}\label{tab:training}
    \centering
    \begin{tabular}{lcc}\hline
        Setting & Pooled model & Factorized MoE \\\hline
        Temporal encoder & GRU & GRU \\
        Observation history & 25 steps ($1.0$~s) & 25 steps ($1.0$~s) \\
        Encoder hidden dimension & 64 & 96 \\
        Expert latent dimension & - & 64 \\
        Decision/fusion hidden dimension & 96 & 128 \\
        Learning rate & 0.0005 & 0.0005 \\
        Batch size & 512 & 512 \\
        Maximum epochs & 80 & 80 \\
        Early-stopping patience & 8 & 8 \\\hline
    \end{tabular}
\end{table}

Table~\ref{tab:evaluation1} reports the LC-prediction performance on the test set over 20 random seeds. The factorized MoE is evaluated using the gain and risk routing labels assigned to each test trajectory, so the comparison reflects predictive performance under specified behavioral routing. The factorized MoE achieves higher balanced accuracy and ROC-AUC than the pooled model, while discrimination remains moderate for both. The decision labels distinguish two temporally adjacent phases, gap seeking and post-decision reaction, whose longitudinal interaction states may be similar, and the decision time is estimated from trajectory data~\citep{kim2027detecting}.

\begin{table}[!htbp]
    \centering
    \caption{Test performance of the pooled and factorized MoE models (mean $\pm$ SD over 20 seeds).}
    \label{tab:evaluation1}
    \begin{tabular}{lccc}
    \hline
    Model & Threshold & Balanced accuracy & ROC-AUC \\\hline
    Pooled & 0.485 $\pm$ 0.018 & 0.522 $\pm$ 0.004 & 0.532 $\pm$ 0.003 \\
    Factorized MoE & 0.498 $\pm$ 0.033 & 0.606 $\pm$ 0.005 & 0.669 $\pm$ 0.005 \\\hline
    \end{tabular}
\end{table}

\section{Lane-changing execution in simulation} \label{sec:appendix_lc}
Table~\ref{tab:lc_execution} compares LC requests and completed maneuvers in the closed-loop simulations under the representative congested condition. The rule-based policy has the highest completion rate, whereas completion rates for the human-referenced policies range from approximately 82\% to 90\%. Differences in completed LC frequency generally follow those in LC requests, indicating that the observed differences in LC frequency are not solely attributable to maneuver completion rates.

\begin{table}[!htbp]
    \caption{LC requests and completed maneuvers in simulation at 60 vpkpl and 20\% AV penetration. Values are means $\pm$ standard deviations across 40 simulation replications per policy.}
    \label{tab:lc_execution}
    \centering
    \begin{tabular}{lccc}\hline
        Policy & Requests (count/AV) & Completed LCs (count/AV) & Completion rate (\%)\\\hline
        Rule   & $19.91 \pm 2.49$ & $19.64 \pm 2.47$ & $98.65 \pm 0.59$ \\
        Pooled & $36.98 \pm 0.93$ & $30.79 \pm 1.65$ & $83.24 \pm 3.17$ \\
        SA     & $42.17 \pm 0.56$ & $35.83 \pm 1.16$ & $84.96 \pm 2.52$ \\
        SC     & $27.36 \pm 1.47$ & $22.36 \pm 1.75$ & $81.98 \pm 8.10$ \\
        CA     & $42.35 \pm 0.79$ & $36.73 \pm 1.45$ & $86.74 \pm 3.48$ \\
        CC     & $34.40 \pm 1.28$ & $30.79 \pm 1.30$ & $89.57 \pm 3.89$\\\hline
    \end{tabular}
\end{table}

\section{Sensitivity to traffic density and AV penetration} \label{sec:appendix_sensitivity}
\begin{figure}[!htbp]
    \centering
    \includegraphics[width=0.99\textwidth]{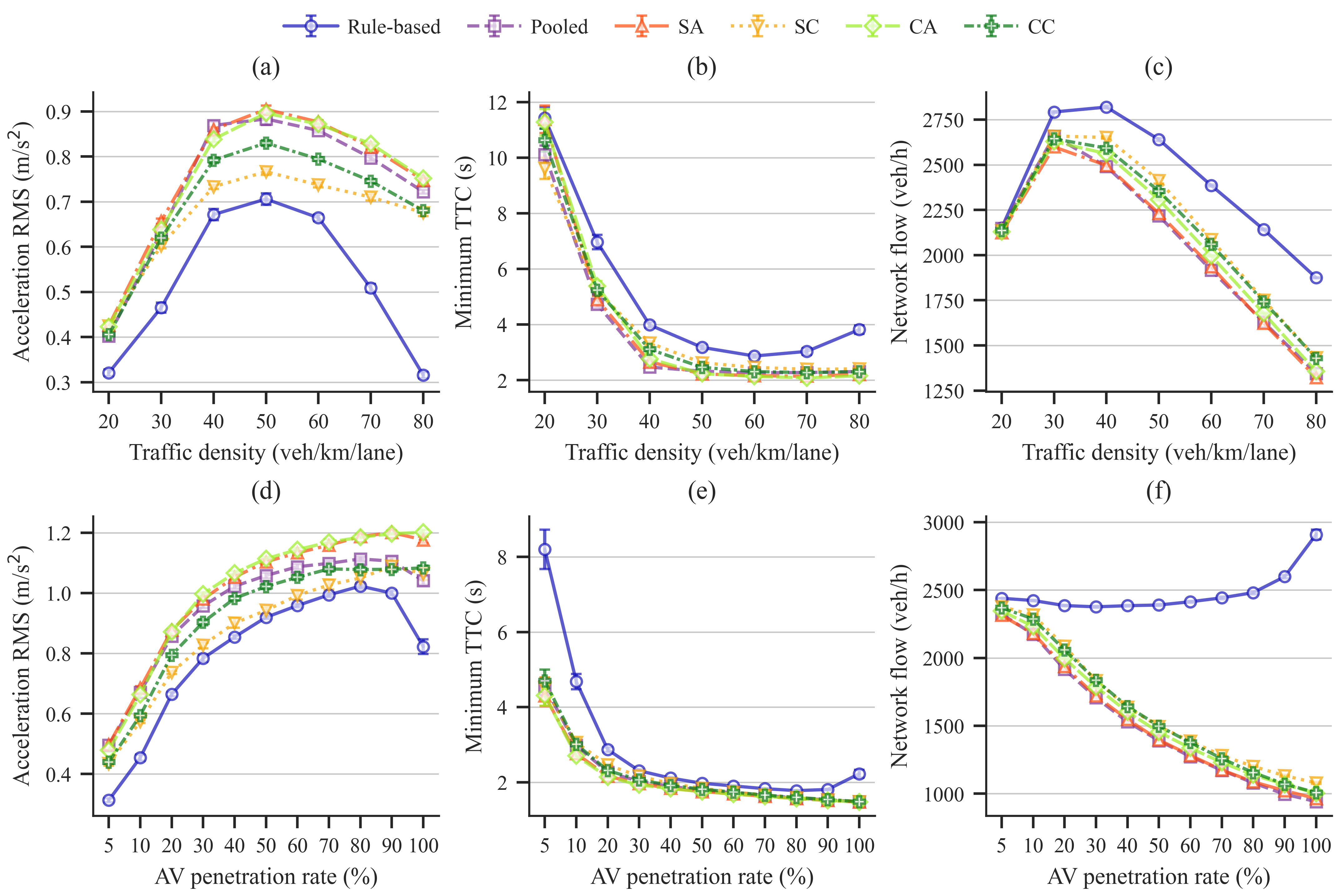}
    \caption{Sensitivity of stability, safety, and efficiency to traffic density and AV penetration. Panels (a)--(c) vary traffic density from 20 to 80 vpkpl at 20\% AV penetration, whereas panels (d)--(f) vary AV penetration from 5\% to 100\% at 60 vpkpl. Panels (a,d) show mean vehicle acceleration RMS, (b,e) mean vehicle minimum TTC, and (c,f) mean network flow. Error bars indicate 95\% confidence intervals across simulation replications.}
    \label{fig:sensitivity}
\end{figure}

Fig.~\ref{fig:sensitivity} shows mean vehicle acceleration RMS, mean vehicle minimum TTC, and network flow across traffic densities of 20--80~vpkpl at 20\% AV penetration and AV penetration rates of 5--100\% at 60~vpkpl.

Policy differences emerge as traffic density increases. Flow is similar across policies at 20~vpkpl, whereas from 30~vpkpl the rule-based policy maintains the highest flow, and its advantage increases under heavier congestion. Among the human-referenced policies, SC and CC maintain higher flow beyond capacity. Acceleration RMS peaks near capacity and then declines, most steeply under the rule-based policy, and differences in minimum TTC among the conditioned policies narrow under heavier congestion.

Increasing AV penetration widens the gap between the rule-based and human-referenced policies. Flow under the rule-based policy remains nearly constant and increases at full penetration, consistent with the shorter desired time headway of AVs, whereas flow under the human-referenced policies decreases steadily. Because all AVs share the same car-following parameters, this decline is associated with the learned LC policies. Minimum TTC becomes similar across the human-referenced policies beyond 20--30\% penetration.

\begin{figure}[!htbp]
    \centering
    \includegraphics[width=0.99\textwidth]{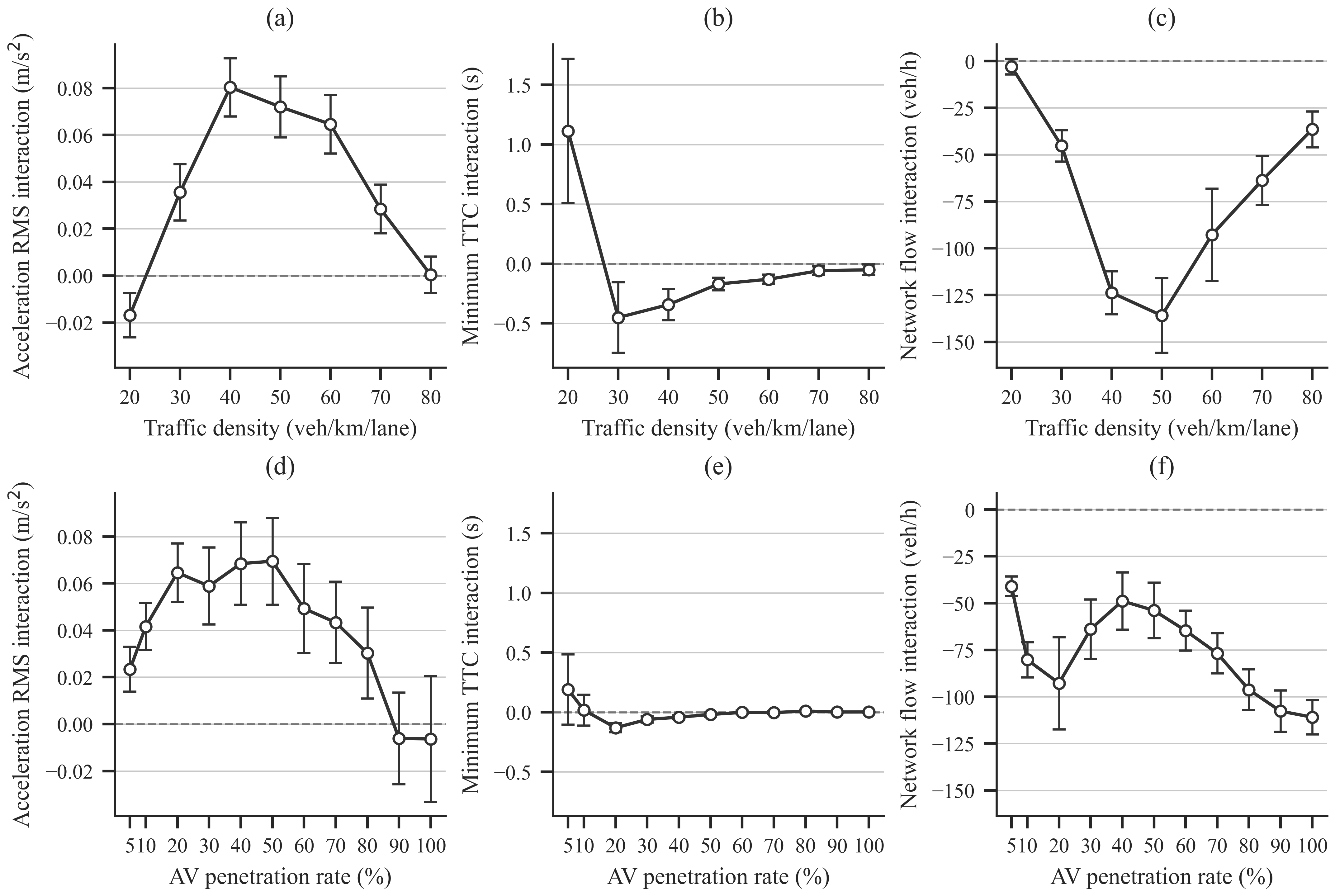}
    \caption{Gain--risk interaction contrasts ($\Delta_{GR}$) for stability, safety, and efficiency across traffic density and AV penetration. Panels (a)--(c) vary traffic density at 20\% AV penetration, whereas panels (d)--(f) vary AV penetration at 60 vpkpl. Panels (a,d) show the interaction in mean vehicle acceleration RMS, (b,e) mean vehicle minimum TTC, and (c,f) mean network flow. Error bars indicate 95\% confidence intervals across simulation replications.}
    \label{fig:interaction_sensitivity}
\end{figure}

Fig.~\ref{fig:interaction_sensitivity} extends the gain--risk interaction contrast ($\Delta_{GR}$) to these conditions. For acceleration RMS, the interaction is positive between 30 and 70~vpkpl and largest near capacity, indicating a larger risk-related difference under gain-seeking conditioning, and it disappears under heavy congestion and at 90--100\% penetration. For minimum TTC, the interaction approaches zero as density increases and vanishes beyond approximately 50\% penetration; once TTC margins become uniformly small, the risk-related difference no longer depends on gain conditioning. For network flow, the interaction remains negative above 20~vpkpl, is largest in magnitude just beyond the density of maximum flow, and remains negative at all tested penetration rates. Thus, the gain--risk combination continues to affect network flow at high AV penetration, even after its interactions in acceleration activity and TTC have vanished.

\bibliographystyle{elsarticle-harv}
\biboptions{authoryear}
\bibliography{references.bib}

\end{document}